\documentclass[10pt,twocolumn]{article}
\usepackage[margin=0.75in]{geometry}
\usepackage[T1]{fontenc}
\usepackage{lmodern,microtype,booktabs,array,amsmath,graphicx,xcolor,xurl}
\usepackage[font=small,labelfont=bf,labelsep=period,skip=6pt]{caption}  %
\usepackage[hidelinks]{hyperref}
\usepackage{listings}
\usepackage{tikz}
\usetikzlibrary{arrows.meta,positioning,fit,backgrounds}
\definecolor{inkline}{HTML}{4A4A4A}
\definecolor{surf}{HTML}{FFFFFF}
\definecolor{commfill}{HTML}{CCE3FD}
\definecolor{compfill}{HTML}{FDDCC8}
\definecolor{appfill}{HTML}{FFFFFF}    %
\definecolor{gpufill}{HTML}{EDEDED}    %
\definecolor{fusedline}{HTML}{3B6FB6}   %
\definecolor{bannerfill}{HTML}{22304A}  %

\newcommand{\smccl}{SMCCL}
\newcommand{\code}[1]{\texttt{#1}}

\title{\smccl{}: Multi-Rank NCCL on a Single GPU}
\author{Subrata Goswami\\Independent Research}
\date{December 2026}

\begin{document}
\maketitle

\begin{abstract}
Distributed GPU code commonly uses communication libraries such as NCCL.
Testing such code requires many GPUs, and therefore access to large and
expensive distributed systems. Existing substitutes each give up part of
the behavior: CPU backends change the numerics, fake process groups skip
communication, and network simulators model only the time spent in the
fabric. This work presents \smccl{}, which runs NCCL's algorithms,
primitives and protocols unmodified on a single GPU. In \smccl{}, each rank
is assigned a set of SMs. A host shim replaces NCCL's initialization,
topology, transport and launch code, and the connectors between ranks are
buffers in the GPU's global memory. \smccl{} runs ranks in three modes. In
cooperative mode, one cooperative kernel launches all ranks, with
\code{blockIdx.y} as the rank and \code{blockIdx.x} as the channel. In
green-context mode, the ranks are threads of one process, and each rank
launches a separate kernel on its partition of SMs. In process-per-rank
mode, each rank is a separate process under CUDA MPS. \smccl{} implements
\code{ncclCommSplit} and group calls. In cooperative mode, it fuses the
collectives of all communicators of a split into one launch. An NCCL API
layer runs NCCL application code and nccl-tests unmodified in all three
modes. Because the device code is the same as NCCL's, reductions follow
NCCL's order, so the results match those of a multi-GPU run. This work
validated \smccl{} in three ways. A total of 1142 collective test cases
matched reference results computed with PyTorch and NumPy. All 12 NCCL data
types gave correct results with all 5 reduction operators. The unmodified
nccl-tests reported no errors with their result checks enabled. This work
also calibrated the bandwidth of one SM, of HBM and of NVLink, using the
same PTX load and store instructions as NCCL's kernels. The calibration
yields a two-parameter cost model that predicts the collective bandwidth of
both libraries. On a single B200 with 8 channels, \smccl{} comes within a
few percent of NCCL's bus bandwidth on two B200s. In process-per-rank mode,
\smccl{} has lower small-message latency: an 8-byte all-reduce takes
7.8~$\mu$s, against 13.2~$\mu$s for NCCL. As a case study, this paper
trains a GPT model as 16 ranks in 2 nodes on a single GPU, with tensor
parallelism inside each node and data parallelism across nodes. In fp32,
the training steps match the same model without parallelism within
rounding error. In bf16, they stay within three times the rounding error of
bf16 runs without parallelism. NCCL's point-to-point kernel also runs
unmodified, and a pipeline-parallel GPT on \smccl{} is fp32 bit-identical
to real NCCL on 2, 4 and 8 B200s. \smccl{} also supports NCCL's device API,
and NVIDIA's MoE library NCCL EP runs on it unmodified. A future companion
paper will show how \smccl{} is used to build and compare parallelism
schemes.

\end{abstract}

\section{Introduction}
\label{sec:intro}

Large-model training distributes one model over many GPUs through tensor,
data, pipeline and expert parallelism, among other
schemes~\cite{megatron,megatron-sc21}. Such a program runs one process per
GPU. Each process is called a \emph{rank}, and the ranks communicate through
collective communication libraries such as NCCL~\cite{nccl}. Bugs in such
programs often involve several ranks at once. Collectives issued in
different orders on different communicators deadlock. An incorrect split
color shards a weight incorrectly. A change of algorithm or protocol changes
the reduction order, and therefore the result. Reproducing such bugs
requires as many GPUs as there are ranks.

The usual substitutes trade fidelity for convenience. A CPU backend such as
Gloo runs the same program, but with different reduction kernels and a
different reduction order. A fake process group skips communication
entirely. Network simulators such as ASTRA-sim~\cite{astrasim,astrasim2} and
SimAI~\cite{simai} predict time but do not compute any data. NCCL does not
allow two ranks of one communicator on the same GPU unless an experimental
option is enabled. Even then, it supports about two ranks per GPU, a single
node, and one process per rank (\S\ref{sec:background}).

\begin{figure*}[t]
\centering
\begin{tikzpicture}[font=\footnotesize,
  box/.style={draw=inkline, rounded corners=2pt, align=center, minimum height=0.95cm, inner sep=1pt, anchor=north west},
  lab/.style={align=right, anchor=east, font=\footnotesize\bfseries}]
\node[lab] at (2.55,-0.475) {Application};
\node[box, fill=appfill, minimum width=4.707cm, text width=4.507cm] at (2.700,0.000) {PyTorch training code\\TP$\times$DP, pipeline};
\node[box, fill=appfill, minimum width=4.707cm, text width=4.507cm] at (7.547,0.000) {NCCL application code\\(unchanged)};
\node[box, fill=appfill, minimum width=4.707cm, text width=4.507cm] at (12.393,0.000) {nccl-tests\\(unchanged)};
\node[lab] at (2.55,-1.645) {Interfaces};
\node[box, fill=compfill, minimum width=5.119cm, text width=4.918cm] at (2.700,-1.170) {Python bindings (\code{smccl})\\collectives, split, send/recv};
\node[box, fill=compfill, minimum width=5.119cm, text width=4.918cm] at (7.958,-1.170) {NCCL API layer (\code{nccl\_api.cu})\\\code{ncclAllReduce}, \code{ncclSend}, \dots};
\node[box, fill=compfill, minimum width=3.883cm, text width=3.683cm] at (13.217,-1.170) {launcher\\thread or process per rank};
\node[lab] at (2.55,-2.815) {Host shim\\{\scriptsize\code{comm.cu}, \code{trees.cu}}};
\node[box, fill=compfill, minimum width=4.707cm, text width=4.507cm, minimum height=0.95cm] at (2.700,-2.340) {communicators,\\split, group fusion};
\node[box, fill=compfill, minimum width=4.707cm, text width=4.507cm, minimum height=0.95cm] at (7.547,-2.340) {topology: nodes,\\rings, trees, PAT};
\node[box, fill=compfill, minimum width=4.707cm, text width=4.507cm, minimum height=0.95cm] at (12.393,-2.340) {connectors,\\channels, chunks};
\node[lab] at (2.55,-4.185) {Launch modes\\{\scriptsize\code{comm.cu}, \code{green.cu}}};
\node[box, fill=compfill, minimum width=4.707cm, text width=4.507cm, minimum height=1.35cm] at (2.700,-3.510) {\textbf{Cooperative}\\one process\\one kernel for all ranks};
\node[box, fill=compfill, minimum width=4.707cm, text width=4.507cm, minimum height=1.35cm] at (7.547,-3.510) {\textbf{Green contexts}\\one process\\one kernel per rank};
\node[box, fill=compfill, minimum width=4.707cm, text width=4.507cm, minimum height=1.35cm] at (12.393,-3.510) {\textbf{Process per rank}\\one process per rank, under MPS\\one kernel per rank};
\node[lab] at (2.55,-5.555) {NCCL device code\\{\scriptsize 2.32.3, unchanged}};
\node[box, fill=commfill, minimum width=3.410cm, text width=3.210cm, minimum height=0.95cm] at (2.700,-5.080) {collectives\\ring, tree, PAT};
\node[box, fill=commfill, minimum width=3.410cm, text width=3.210cm, minimum height=0.95cm] at (6.250,-5.080) {point-to-point\\\code{sendrecv.h}};
\node[box, fill=commfill, minimum width=3.751cm, text width=3.551cm, minimum height=0.95cm] at (9.800,-5.080) {primitives, protocols\\Simple, LL, LL128};
\node[box, fill=commfill, minimum width=3.410cm, text width=3.210cm, minimum height=0.95cm] at (13.690,-5.080) {device API (LSA)\\windows, barriers};
\node[lab] at (2.55,-7.575) {Single GPU};
\draw[inkline, rounded corners=2pt, fill=gpufill] (2.700,-6.250) rectangle (7.407,-8.900);
\draw[inkline, fill=commfill] (2.820,-6.370) rectangle (7.287,-7.230);
\node[draw=inkline, very thin, fill=surf, minimum width=1.05cm, minimum height=0.70cm, inner sep=0pt, anchor=north west, font=\scriptsize] at (2.950,-6.450) {rank 0};
\node[draw=inkline, very thin, fill=surf, minimum width=1.05cm, minimum height=0.70cm, inner sep=0pt, anchor=north west, font=\scriptsize] at (4.250,-6.450) {rank 1};
\node[draw=inkline, very thin, fill=surf, minimum width=1.20cm, minimum height=0.70cm, inner sep=0pt, anchor=north west, font=\scriptsize] at (6.000,-6.450) {rank $n{-}1$};
\node at (5.650,-6.800) {$\cdots$};
\node[font=\scriptsize] at (5.053,-7.480) {rank = row of the grid (\code{blockIdx.y})};
\node[draw=inkline, fill=surf, rounded corners=1pt, align=center, font=\scriptsize, minimum width=4.27cm, minimum height=0.80cm, inner sep=1pt] at (5.053,-8.270) {connectors in global memory};
\draw[inkline, rounded corners=2pt, fill=gpufill] (7.547,-6.250) rectangle (12.254,-8.900);
\draw[fusedline, dashed, thick] (7.707,-6.370) rectangle (8.937,-7.230);
\node[draw=inkline, fill=commfill, minimum width=1.05cm, minimum height=0.70cm, inner sep=0pt, anchor=north west, font=\scriptsize] at (7.797,-6.450) {rank 0};
\draw[fusedline, dashed, thick] (9.007,-6.370) rectangle (10.237,-7.230);
\node[draw=inkline, fill=commfill, minimum width=1.05cm, minimum height=0.70cm, inner sep=0pt, anchor=north west, font=\scriptsize] at (9.097,-6.450) {rank 1};
\draw[fusedline, dashed, thick] (10.757,-6.370) rectangle (12.137,-7.230);
\node[draw=inkline, fill=commfill, minimum width=1.20cm, minimum height=0.70cm, inner sep=0pt, anchor=north west, font=\scriptsize] at (10.847,-6.450) {rank $n{-}1$};
\node at (10.497,-6.800) {$\cdots$};
\node[font=\scriptsize] at (9.900,-7.480) {one SM partition per rank};
\node[draw=inkline, fill=surf, rounded corners=1pt, align=center, font=\scriptsize, minimum width=4.27cm, minimum height=0.80cm, inner sep=1pt] at (9.900,-8.270) {connectors in global memory};
\draw[inkline, rounded corners=2pt, fill=gpufill] (12.393,-6.250) rectangle (17.100,-8.900);
\node[draw=inkline, fill=commfill, minimum width=1.05cm, minimum height=0.70cm, inner sep=0pt, anchor=north west, font=\scriptsize] at (12.643,-6.450) {rank 0};
\node[draw=inkline, fill=commfill, minimum width=1.05cm, minimum height=0.70cm, inner sep=0pt, anchor=north west, font=\scriptsize] at (13.943,-6.450) {rank 1};
\node[draw=inkline, fill=commfill, minimum width=1.20cm, minimum height=0.70cm, inner sep=0pt, anchor=north west, font=\scriptsize] at (15.693,-6.450) {rank $n{-}1$};
\node at (15.343,-6.800) {$\cdots$};
\node[font=\scriptsize] at (14.747,-7.480) {MPS runs the ranks side by side};
\node[draw=inkline, fill=surf, rounded corners=1pt, align=center, font=\scriptsize, minimum width=4.27cm, minimum height=0.80cm, inner sep=1pt] at (14.747,-8.270) {connectors in global memory,\\shared through CUDA IPC};
\node[draw=inkline, fill=appfill, minimum width=0.35cm, minimum height=0.25cm, anchor=west] (l1) at (2.70,-9.250) {};
\node[anchor=west] at (l1.east) {application};
\node[draw=inkline, fill=compfill, minimum width=0.35cm, minimum height=0.25cm, anchor=west] (l2) at (5.00,-9.250) {};
\node[anchor=west] at (l2.east) {\smccl{} code (host)};
\node[draw=inkline, fill=commfill, minimum width=0.35cm, minimum height=0.25cm, anchor=west] (l3) at (8.35,-9.250) {};
\node[anchor=west] at (l3.east) {NCCL's code or a kernel that runs it};
\node[draw=inkline, fill=gpufill, minimum width=0.35cm, minimum height=0.25cm, anchor=west] (l4) at (14.10,-9.250) {};
\node[anchor=west] at (l4.east) {hardware};
\end{tikzpicture}
\caption{This figure shows the layers of \smccl{} and its three launch modes.
Applications call \smccl{} through its Python bindings or through the NCCL
API. The host shim replaces NCCL's host code. It builds the communicators, the
topology and the connectors. The columns below it show how the modes differ.
Cooperative mode launches one kernel that holds every rank. With green contexts
and with a process per rank, each rank launches a kernel. A dashed outline marks
the SM partition of a green context. The device code is NCCL's, copied
unchanged, and it is the same in every mode. The connectors between ranks are
buffers in global memory, which the processes of process-per-rank mode share
through CUDA IPC.}
\label{fig:layers}
\end{figure*}
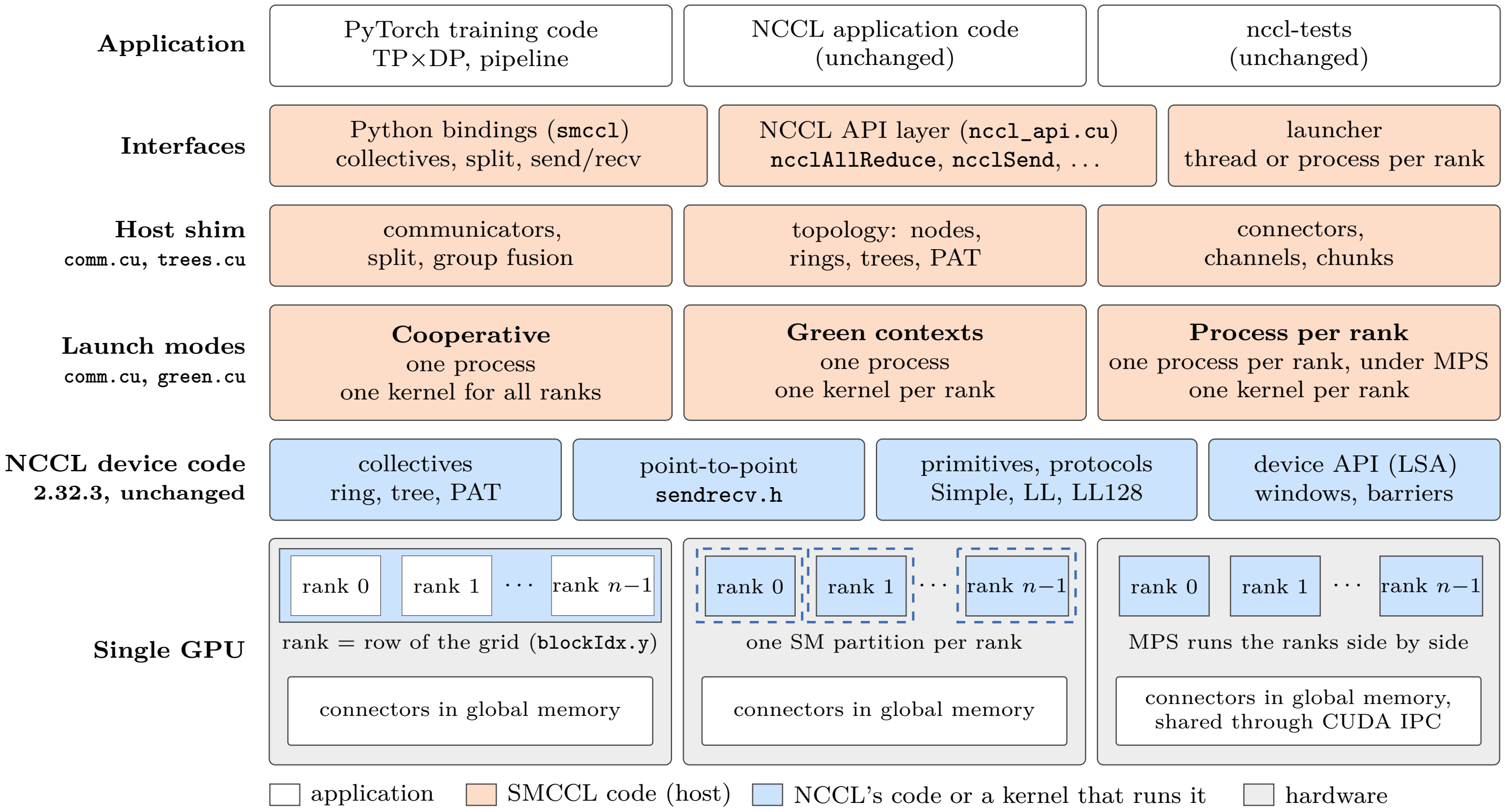

\smccl{} takes a different approach. It runs NCCL's device code, unmodified,
for every rank on a single GPU. A rank is a set of SMs, and each channel of
a rank runs as one CTA on a separate SM. In cooperative mode, one launch
runs all ranks, with \code{blockIdx.y} as the rank and \code{blockIdx.x} as
the channel. The connectors that NCCL would place across NVLink or the
network are buffers in the GPU's global memory. Only the host side differs
from NCCL: a shim builds the communicators, rings and trees, lays out the
connectors, and launches the kernels. Because the algorithms, primitives and
protocols are NCCL's code, every rank performs the same operations in the
same order as on a cluster with the same rings, trees and channels.
Figure~\ref{fig:layers} shows the layers of \smccl{}.

\paragraph{Contributions.}
\begin{itemize}
\item A mapping of NCCL's execution model onto a single GPU, with ranks as
  sets of SMs, channels as CTAs and connectors in global memory, which
  compiles the device code of NCCL 2.32.3 unmodified (\S\ref{sec:design}).
\item Topology without the hardware. Nodes and localRanks, as well as NCCL's
  rings, double binary tree and PAT (Parallel Aggregated Trees), are built
  from a declared node shape.
\item \code{ncclCommSplit} with \code{splitShare}, and group calls that fuse
  the collectives of all communicators of a split into a single launch.
\item An NCCL API layer and a launcher that run NCCL application code and
  the unmodified nccl-tests in three launch modes: one cooperative kernel,
  green contexts, and one process per rank under MPS.
\item An evaluation of correctness, and a comparison of latency and bandwidth
  with NCCL on B200s (\S\ref{sec:eval}).
\item A calibration of one SM, HBM and NVLink with the same PTX load and
  store instructions as NCCL's kernels, and a two-parameter cost model of one
  SM that predicts the collective bandwidth of both libraries. Each library
  reaches 84--95\% of its prediction (\S\ref{sec:eval-calib}).
\item Support for NCCL's device API (symmetric windows, LSA pointers and
  barriers), on which NVIDIA's NCCL EP runs unmodified
  (\S\ref{sec:design-devapi}).
\item Use cases (\S\ref{sec:usecases}). A GPT is trained as 16 ranks on a
  single GPU, with tensor parallelism (TP) inside a node and data
  parallelism (DP) across nodes, in fp32 and bf16 (\S\ref{sec:eval-gpt}).
  The same GPT also runs as a pipeline with Megatron's 1F1B schedules, and
  its results are fp32 bit-identical to real NCCL on 2, 4 and 8 B200s
  (\S\ref{sec:eval-pp}).
\end{itemize}

\paragraph{What \smccl{} is not.} \smccl{} does not predict absolute time on
a cluster, because all ranks share the SMs, L2 cache and memory bus of a
single GPU. Section~\ref{sec:fidelity} states which results carry over to a
multi-GPU run and which do not. A future companion
paper~\cite{smccl-usecases} will measure how well \smccl{} on a single GPU
predicts which of several parallelism designs is faster on a cluster.

\section{Background: NCCL's execution model}
\label{sec:background}

This paper uses NCCL's terms throughout~\cite{nccl,demystifying-nccl}.

\paragraph{Communicators and ranks.} A communicator is a group of ranks
that run collectives together. Usually each rank is one process that drives
a single GPU. NCCL does not create any communicator automatically. The
application usually first creates a communicator that contains every rank. Rank 0 calls
\code{ncclGetUniqueId} and sends the id to the other ranks, for example over
MPI, and then every rank calls \code{ncclCommInitRank} with that id. NCCL groups ranks by host into
\emph{nodes}. A rank's \emph{localRank} is its index inside its node. The
number of ranks per node is \emph{localRanks}, and the number of nodes is
\emph{nNodes}.

Multi-dimensional parallelism requires one communicator for each group of ranks
in each dimension. With tensor parallelism (TP) inside each node and data
parallelism (DP) across nodes, for example, the GPUs of each node form one TP
communicator, and the GPUs with the same localRank on every node form one DP
communicator. Each GPU is then a member of two communicators, with a
different rank number in each. \code{ncclCommSplit(comm, color, key)} creates
such communicators from an existing one, and every rank of the parent calls
it. Ranks that pass the same color are placed in the same new communicator,
where they are numbered in the order of their keys. A rank that passes
\code{NCCL\_SPLIT\_NOCOLOR} as its color joins none of the new communicators
and receives a null communicator. With \code{splitShare}, the new
communicators share the parent's resources. Frameworks therefore split by
node to create the TP communicators and by localRank to create the DP
communicators.

\paragraph{Channels and connectors.} A collective runs on \emph{nChannels}
channels. A channel is one CTA (thread block) of NCCL's kernel on each rank's
GPU, and each channel has a separate ring and tree. In general, an SM can hold
several CTAs at once, but NCCL sizes its kernels for one CTA per SM, so a
collective with $C$ channels uses $C$ SMs on each GPU.

Neighboring ranks in a channel exchange data through a \emph{connector}, in
which the sender writes into the receiver's buffer. Head and tail counters
in the connector provide flow control. NCCL chooses a transport
for each connector. Inside a node, the P2P transport puts the buffer in the
peer GPU's memory, and the sender's SMs write into it over NVLink or PCIe.
Without peer access, the SHM (shared memory) transport stages the data in
host memory that both ranks can access. Between
nodes, the network transport uses RDMA over InfiniBand or RoCE when such a
NIC is present, and TCP sockets otherwise. A CPU proxy thread drives it. The
kernel tells the proxy that a chunk is ready, and the proxy posts the RDMA
writes to the NIC. With GPUDirect RDMA (GDR), the NIC reads and writes GPU
memory directly. Without GDR, the data is staged through host memory. Kernels
written against NCCL's device API can also use GPU-Initiated Networking
(GIN). GIN has a proxy backend and GPU-direct backends. With the
GPU-direct backend for InfiniBand, which uses IBGDA (InfiniBand GPUDirect
Async), GPU threads post the RDMA operations to the NIC directly, without a
CPU proxy.

\paragraph{Primitives, algorithms and protocols.} Device code is built from
primitives (\code{directSend}, \code{recvReduceSend},
\code{directRecvReduceDirectSend}, \dots) composed into algorithms: Ring,
Tree (a chain inside a node and a double binary tree across nodes), and PAT.
PAT (Parallel Aggregated Trees) runs all-gather and reduce-scatter in about
$\log_2 n$ steps instead of a ring's $n-1$ steps, and NCCL uses it only with
one rank per node. Each algorithm runs over one of three protocols: Simple (bulk
data with fences), LL (8-byte stores that carry a flag with every 4 bytes of
data) and LL128 (128-byte lines with an embedded flag). NCCL's tuner picks the
algorithm, protocol and channel count with a cost model.

\paragraph{Group calls and launch.} Between \code{ncclGroupStart} and
\code{ncclGroupEnd}, a rank may issue operations on several communicators, in
any order relative to other ranks. At \code{ncclGroupEnd}, NCCL launches
one kernel per communicator on each GPU, which runs all of the group's
operations on that communicator, with one CTA per channel.

\paragraph{Several ranks on a single GPU.} By default, NCCL rejects a
communicator in which two ranks use the same GPU. Initialization returns
\code{ncclInvalidUsage} with the message ``Multiple Ranks are using the same
GPU/Partition''. Since NCCL 2.30, an experimental option,
\code{NCCL\_MULTI\_RANK\_GPU\_ENABLE=1}, removes this check~\cite{nccl-env}.
Each rank then allocates its channels and launches its kernels
independently. NCCL's documentation warns that enough SMs and memory must be
available for all ranks, or NCCL may hang. In the default configuration, it
supports at most two ranks per GPU. Driving several ranks on the same GPU from
threads of one process is not supported, NVLS is disabled, and all ranks see a
single node, since they share a single host and a single GPU.

\section{Design}
\label{sec:design}

\smccl{} keeps everything NCCL runs on the GPU and replaces everything it
runs on the host (Figure~\ref{fig:layers}). It runs the ranks in one of three
launch modes.\label{sec:modes} \emph{Cooperative} mode runs every rank in one
process and one kernel. It is the fastest mode to iterate in, and it fuses
group calls. In \emph{green-context} mode, the ranks are threads of one
process, and each rank gets a CUDA green context with its own SM partition
and launches its own kernel. \emph{Process-per-rank} mode follows NCCL's
usual model. Each rank is a process under MPS, the ranks share connection
memory through CUDA IPC, and they coordinate through POSIX shared memory.
Table~\ref{tab:mapping} summarizes the mapping from NCCL to \smccl{} for each
mode.

\begin{table*}[t]
\centering\small
\newcolumntype{L}[1]{>{\raggedright\arraybackslash}p{#1}}%
\newcommand{\allmodes}[1]{\multicolumn{3}{>{\raggedright\arraybackslash}p{\dimexpr0.775\textwidth+4\tabcolsep\relax}@{}}{#1}}%
\begin{tabular}{@{}L{0.15\textwidth}L{0.265\textwidth}L{0.265\textwidth}L{0.245\textwidth}@{}}
\toprule
NCCL & \smccl{}, cooperative & \smccl{}, green contexts & \smccl{}, process per rank \\
\midrule
rank (usually a single GPU) & a row of one grid; on the host, the caller or a thread & a thread with its own green context (SM partition) & a process under MPS \\ \addlinespace[3pt]
kernel launch per rank & one cooperative launch for all ranks; rank = \code{blockIdx.y} & one kernel per rank, on its own SMs & one kernel per rank, from its own process \\ \addlinespace[3pt]
connector & head, tail and buffers in global memory & head, tail and buffers in global memory & the same, shared between the processes with CUDA IPC \\ \addlinespace[3pt]
group call & fused into one launch (Python bindings); one launch per communicator (NCCL API) & one launch per communicator, as in NCCL & one launch per communicator, as in NCCL \\
\midrule
\multicolumn{4}{@{}l@{}}{\emph{The same in all three modes}} \\ \addlinespace[2pt]
channel & \allmodes{one CTA (\code{blockIdx.x}) on its own SM} \\ \addlinespace[3pt]
communicator & \allmodes{one \code{ncclKernelComm} and its \code{ncclDevChannel}s per rank} \\ \addlinespace[3pt]
node, localRank & \allmodes{declared: rank $r$ is on node $\lfloor r/\mathit{localRanks}\rfloor$} \\ \addlinespace[3pt]
\code{ncclCommSplit}, \code{splitShare} & \allmodes{every rank's color and key are gathered on the host before the child communicators are built} \\
\bottomrule
\end{tabular}
\caption{This table lists NCCL concepts and their \smccl{} counterparts in each of
the three launch modes. The upper rows differ between the modes. The lower
rows are the same in all three.}
\label{tab:mapping}
\end{table*}

\subsection{Ranks as SM sets}
\label{sec:design-ranks}
NCCL's kernel entry point, \code{ncclKernelMain}, receives a pointer to a
block of arguments that holds one rank's communicator and the work to do. It
runs one channel in each CTA, and \code{blockIdx.x} selects the channel.
\smccl{} calls \code{ncclKernelMain} unchanged from a thin wrapper kernel. The
three launch modes differ only in how many ranks one launch covers.

In cooperative mode, one launch covers every rank. Its grid has
$\mathit{nChannels} \times \mathit{nRanks}$ CTAs, where \code{blockIdx.x} is
the channel, as in NCCL, and \code{blockIdx.y} is the rank. The host stores
the argument blocks of all ranks one after another in GPU memory, 4096 bytes
apart. The wrapper passes \code{ncclKernelMain} the block at
\code{args + blockIdx.y * 4096}, so each row of CTAs sees exactly the
arguments that NCCL's host code would have built for that rank. The launch is
cooperative, which guarantees that all CTAs are resident at the same time.
Without that guarantee, a CTA in a ring could wait forever for a rank whose
CTAs have not been scheduled.

\begin{figure*}[t]
\centering
\includegraphics[width=\textwidth]{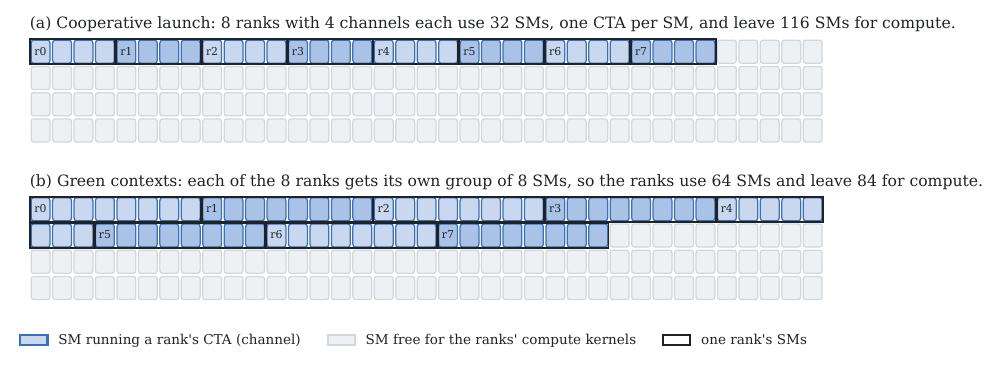}
\caption{This figure shows ranks as SM sets on a single B200, which has 148 SMs. It is a
schematic, because the hardware scheduler places CTAs on SMs, not \smccl{}. (a)
A cooperative launch is a grid of $\mathit{nChannels}\times\mathit{nRanks}$
CTAs, with one CTA per SM. Here 8 ranks with 4 channels each hold 32 SMs. The
other 116 SMs are free for the ranks' compute kernels. (b) With green contexts,
each rank launches on its own partition of 8 SMs. A B200 can be split into at
most 18 such partitions.}
\label{fig:smmap}
\end{figure*}

In green-context mode and process-per-rank mode, each rank launches its own
kernel with a grid of $\mathit{nChannels}$ CTAs and passes its own argument
block, as in NCCL. With green contexts, the kernel runs on the rank's own
partition of SMs (Figure~\ref{fig:smmap}b), so the ranks never compete for
SMs. Under MPS, the ranks' kernels share all of the GPU's SMs. In both modes,
the ranks meet on the host before they launch, for the reason given in
\S\ref{sec:impl}.

In every mode, NCCL assumes one CTA per SM and sizes registers and shared
memory for that. \smccl{} enforces this with
\code{\_\_launch\_bounds\_\_(NCCL\_MAX\_NTHREADS, 1)} and with shared-memory
padding. The cost of this design is a hard limit. All ranks' CTAs must fit on
the GPU at once, so $\mathit{nRanks}\times\mathit{nChannels}$ cannot exceed
the SM count, which is 48 on GB10 and 148 on B200.

\subsection{Connectors in global memory}
\label{sec:design-connectors}
NCCL connects two ranks of a channel with one connector for each direction.
\smccl{} creates a connector for every directed link that the rings, trees
and PAT of a channel use. A ring link and a tree link between the same pair
of ranks share one connector, as in NCCL. Each connector gets the layout that
NCCL's P2P transport would produce for two GPUs in one process. It holds a
send control block with the sender's head, a receive control block with the
receiver's tail, and one receive buffer for each protocol (LL, LL128 and
Simple), with NCCL's default sizes. All connectors of a communicator are
carved out of one zeroed allocation in the GPU's memory.

The sender's and the receiver's device structures point to the same
connector. The sender writes a step of data into the buffer and advances the
tail. The receiver waits for the tail, consumes the step and advances the
head, which tells the sender that the slot is free again. NCCL's primitives
therefore run unchanged, and a write ``to the next GPU'' is a store to
another part of the same HBM.

The three launch modes differ in who allocates this memory and how each rank
reaches it. In cooperative mode, one process allocates the memory with
\code{cudaMalloc} and builds the device structures of every rank, and one
kernel uses them all. Green-context mode uses the same memory and the same
structures. The green contexts of one process share its address space, so
each rank's kernel uses the same pointers, even though it runs in a context
of its own. In process-per-rank mode, each rank is a process with its own
address space. Rank 0 of each communicator allocates the connector memory
and publishes a CUDA IPC handle for it in the communicator's POSIX
shared-memory segment. The other processes wait for the handle and open the
memory with CUDA IPC. Every process computes the same topology, so each
connector sits at the same offset in every process, and each process builds
its own device structures from its own mapping of the memory.

Point-to-point operations need connectors of their own. \code{ncclSend} and
\code{ncclRecv} can connect any two ranks, not only neighbors in a ring or a
tree, so these connectors are separate from the ones above. In the two
in-process modes, \smccl{} creates the connector between two ranks the first
time they exchange data, as NCCL does. This does not work with a process per
rank. There, the connector memory of a communicator is a single allocation of
fixed size, which the other processes open once, when the communicator is
created. A connector made later would have no memory that the other processes
could reach. In process-per-rank mode, \smccl{} therefore creates the
point-to-point connectors of every ordered pair of ranks in advance, when it
creates the communicator. To limit the memory this takes, it creates them on
at most 8 channels.

\subsection{Topology without hardware}
When NCCL creates a communicator, it first finds the nodes. Each rank
reports a hash of its host name, and ranks with the same hash form one node.
NCCL then detects the hardware of each node (GPUs, NVLink, PCIe switches and
NICs) as a topology graph, and searches that graph for rings and trees that
use the fastest links. On a single GPU, this would find nothing useful: every rank
has the same host and the same GPU, so NCCL would see a single node.

\smccl{} instead takes the node shape as input. The \emph{node shape} is the
number of nodes and the number of ranks on each node, $\mathit{nNodes} \times
\mathit{localRanks}$. A cluster of 2 machines with 8 GPUs each has the shape
$2 \times 8$, and 4 machines with 4 GPUs each have the shape $4 \times 4$.
Both have 16 ranks. The user declares \emph{localRanks}, and \smccl{}
places rank $r$ on node $\lfloor r/\mathit{localRanks}\rfloor$. With 16 ranks
and $\mathit{localRanks}=8$, for example, ranks 0--7 form node 0 and ranks
8--15 form node 1. In Python, the user passes \emph{localRanks} to
\code{smccl.Comm(nRanks, local\_ranks=\dots)}. This class is part of \smccl{},
not of NCCL. One \code{smccl.Comm} object in one process holds every
rank of the communicator, whereas in NCCL each rank creates its own handle,
an \code{ncclComm\_t}, with \code{ncclCommInitRank}. With the NCCL API,
\smccl{} reads \emph{localRanks} from \code{LOCAL\_WORLD\_SIZE}, as
\code{torchrun} sets it, and \code{ncclCommInitRank} keeps its usual
arguments.

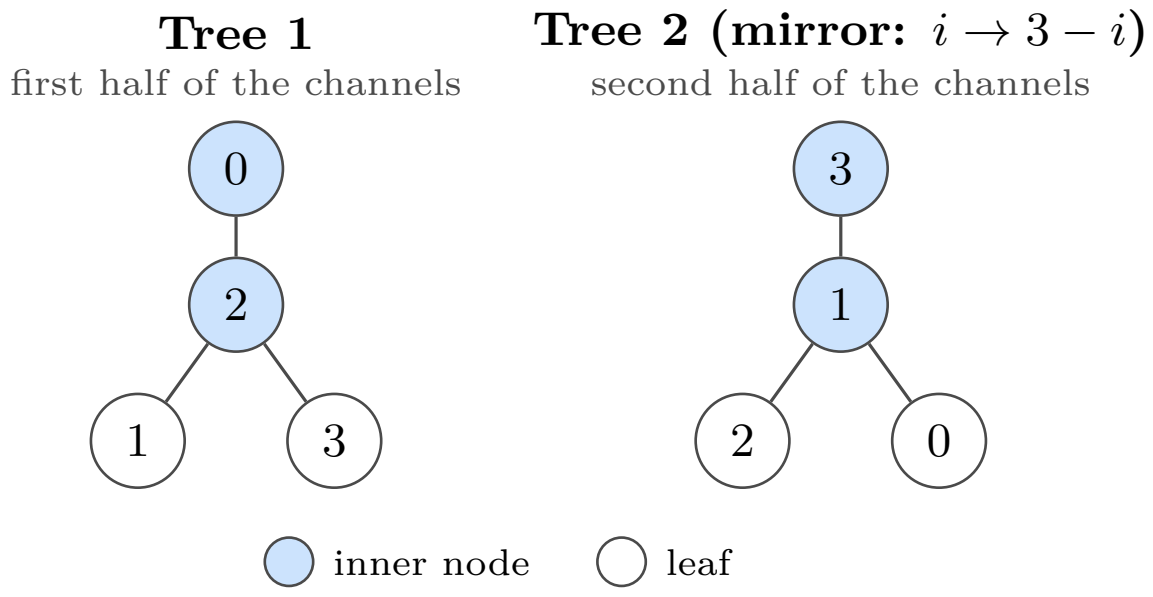
\begin{figure}[t]
\centering
\begin{tikzpicture}[
  nd/.style={circle, draw=inkline, line width=0.5pt, minimum size=6.2mm, inner sep=0pt, font=\small},
  inner/.style={nd, fill=commfill},
  leaf/.style={nd, fill=white},
  ed/.style={draw=inkline, line width=0.6pt},
  ttl/.style={font=\small\bfseries, align=center},
  sub/.style={font=\scriptsize, align=center, text=inkline}]
  \node[ttl] at (0,0.75) {Tree 1};
  \node[sub] at (0,0.42) {first half of the channels};
  \node[inner] (a0) at (0,-0.15) {0};
  \node[inner] (a2) at (0,-1.05) {2};
  \node[leaf]  (a1) at (-0.65,-1.95) {1};
  \node[leaf]  (a3) at (0.65,-1.95) {3};
  \draw[ed] (a0) -- (a2); \draw[ed] (a2) -- (a1); \draw[ed] (a2) -- (a3);
  \node[ttl] at (4.0,0.75) {Tree 2 (mirror: $i \to 3-i$)};
  \node[sub] at (4.0,0.42) {second half of the channels};
  \node[inner] (b3) at (4.0,-0.15) {3};
  \node[inner] (b1) at (4.0,-1.05) {1};
  \node[leaf]  (b2) at (3.35,-1.95) {2};
  \node[leaf]  (b0) at (4.65,-1.95) {0};
  \draw[ed] (b3) -- (b1); \draw[ed] (b1) -- (b2); \draw[ed] (b1) -- (b0);
  \node[inner, minimum size=3.2mm] (k1) at (0.35,-2.75) {};
  \node[anchor=west, font=\scriptsize] at (k1.east) {inner node};
  \node[leaf, minimum size=3.2mm] (k2) at (2.55,-2.75) {};
  \node[anchor=west, font=\scriptsize] at (k2.east) {leaf};
\end{tikzpicture}
\caption{This figure shows NCCL's double binary tree over 4 nodes. Tree 2 is
the mirror image of tree 1, in which node $i$ takes the place of node $3-i$.
Nodes 1 and 3 are leaves in tree 1 and inner nodes in tree 2, and nodes 0
and 2 are the reverse.}
\label{fig:dtree}
\end{figure}

From this shape, \smccl{} builds the same algorithm structures that NCCL
would build on such a cluster. For Ring, it builds one ring per channel,
which visits the ranks in order $0, 1, \dots, n-1$ and back to 0. For Tree,
it compiles NCCL's tree construction (\code{graph/trees.cc}) unchanged, so the tree has
the same shape as on a cluster. The tree has two levels. Inside each node,
the ranks form a chain, in which each rank passes data to the next one.
Across nodes, the nodes form a binary tree, in which each node is linked to
a parent node and to at most two child nodes, through the first ranks of its
chain. In a binary tree, an inner node, which has children, does more work than
a leaf. In an all-reduce, an inner node receives data from two children, adds
it to its own and sends the sum up. Later it receives the result and sends it
down to both children. Its links therefore carry about twice as much data as
a leaf's. NCCL balances this with two trees over the nodes, which it calls a
\emph{double binary tree}, arranged so that the leaves of one tree are the
inner nodes of the other. Figure~\ref{fig:dtree} shows the two trees for 4 nodes.
The first tree has node 0 as its root, node 2 below it, and nodes 1 and 3 as
leaves under node 2. The second tree is the \emph{mirror image} of the first.
It has the same shape, but every node number $i$ is replaced by $n-1-i$,
where $n$ is the number of nodes. With 4 nodes, node 3 takes the place of
node 0, node 1 the place of node 2, and so on, so the second tree has node 3
as its root, node 1 below it, and nodes 2 and 0 as leaves. With an odd number
of nodes, NCCL shifts every node number by one instead of mirroring it. Half of the channels use each tree, so half
of the data flows through each. Every node is then an inner node for one
half of the data and a leaf for the other half, and the extra work is spread
over all nodes.

PAT, NCCL's third algorithm, is separate from the double binary tree, which
NCCL uses for all-reduce. PAT (Parallel Aggregated Trees) runs all-gather and
reduce-scatter, and NCCL uses it only when every node has exactly one rank.
Over its steps, a rank exchanges data with the ranks at distances 1, 2, 4,
and so on, in both directions, so the collective takes about $\log_2 n$
steps instead of a ring's $n-1$. When \emph{localRanks} is 1, \smccl{}
connects each rank to the ranks at these distances, as NCCL's transport
setup does, and runs NCCL's PAT device code unchanged.

The node shape therefore changes the structure of the algorithms, and with it
their reduction order, exactly as on a cluster. With 16 ranks as 2 nodes of
8, a tree all-reduce adds the values of each node's 8 ranks along a chain and
then combines the 2 nodes. As 4 nodes of 4, it adds them in a different
order, and a bf16 result can differ in its last bits. On a single GPU, the node shape
changes how the data moves, but every link stays equally fast.

\subsection{Communicator split}
\label{sec:design-split}
Distributed training programs use a communicator split to build the
communicators of each parallel dimension from a first communicator that
holds every rank. Take tensor parallelism inside each node and data
parallelism across nodes, on 2 nodes of 8 GPUs. The program splits its
16-rank communicator twice. With the node as the color, the split gives the
two TP communicators \{0--7\} and \{8--15\}. With the localRank as the
color, it gives the eight DP communicators \{0,8\}, \dots, \{7,15\}.
Pipeline and expert parallelism add communicators in the same way.
Frameworks such as PyTorch can create these groups with \code{ncclCommSplit}
instead of creating each communicator from scratch with
\code{ncclCommInitRank}. A split needs no new exchange of unique ids, and
with \code{splitShare}, the children reuse the parent's resources. The GPT
case study in \S\ref{sec:eval-gpt} uses exactly these two splits.

\code{smcclCommSplit} takes every rank's color and key at once and builds
each child communicator with its own rings, trees and connectors. Through
the NCCL API, each rank calls \code{ncclCommSplit} as in NCCL, in any of the
three modes. The call waits until every rank of the parent has made it, and
the child communicators are then built from the colors and keys of all
ranks. A child
communicator inherits its parent's nodes. Ranks taken from one node form one
node, and ranks taken one from each node give one rank per node, so that PAT
applies. Unlike NCCL, \smccl{} requires every child to have the same number
of ranks on each node, with those ranks consecutive in key order, because its
topology assumes a single value of \emph{localRanks}. The splits by node and
by localRank, which give the TP and DP communicators, always satisfy this
rule.

\subsection{Fused group calls}
\label{sec:design-fused}
In NCCL, a \emph{group call} is a sequence of NCCL calls between
\code{ncclGroupStart} and \code{ncclGroupEnd}. The calls inside the group
are only recorded. NCCL launches them together at \code{ncclGroupEnd}.
Programs use group calls for three reasons: to issue a collective on several
communicators from one thread without a deadlock, to pair the
\code{ncclSend} and \code{ncclRecv} calls of an exchange, and to save launch
overhead when they issue several operations at once. NCCL still launches at
least one kernel for each communicator in the group.

\smccl{} can do better in cooperative mode, because all ranks of all
communicators run on the same GPU. Through the Python bindings
(\code{smccl.group\_start} and \code{smccl.group\_end}, or the
\code{smccl.group()} context manager), \smccl{} fuses the collectives of a
group call into a single cooperative launch. The communicators must have
been split from the same root communicator, and the collectives must use the
same kernel, the same launch shape and the same stream. In the fused launch,
\code{blockIdx.y} runs first over the ranks of the first communicator, then
over the ranks of the second, and so on. Take the two TP communicators of
\S\ref{sec:design-split}, \{0--7\} and \{8--15\}. An all-reduce on both in
one group call costs one launch instead of two. Two limits apply. If the
collectives need more CTAs than the GPU can run at once, \smccl{} spreads
them over several launches. Two collectives on the same communicator always
go to separate launches, in the order in which they were issued. The fused
communicators share one abort flag, so a timeout in one aborts all of them.

Fusion is implemented only in cooperative mode, through the Python
bindings. The NCCL API and the other two modes launch each collective of a
group call separately. With the NCCL API in cooperative mode, one launch
runs all ranks of the collective's communicator. With green contexts and
with a process per rank, each rank launches its own kernel for each
collective. Each rank launches its collectives in the order in which their
communicators were created, so all ranks launch them in the same order.
NCCL instead runs all collectives of a group call on one communicator in a
single kernel per GPU. \smccl{} does not do this yet (\S\ref{sec:limits}).

\subsection{NCCL application code, unchanged}
\smccl{} also runs C and C++ programs written against NCCL's API, such as
nccl-tests, without changes to their source. Two pieces make this work.
The first is \code{csrc/nccl\_api.cu}, which implements NCCL's functions
(\code{ncclCommInitRank}, \code{ncclAllReduce}, \code{ncclSend} and so on)
on top of \smccl{}. The program links against it instead of against NCCL.

The second is a launcher. On a cluster, a program written against NCCL runs
as one process per GPU, and a tool such as \code{torchrun} or
\code{mpirun} starts those processes. It gives each process environment
variables that tell it its rank (\code{RANK}, \code{LOCAL\_RANK}) and the
size of the job (\code{WORLD\_SIZE}, \code{LOCAL\_WORLD\_SIZE}). \smccl{}'s
launcher plays this role on a single GPU. The program is compiled with its
\code{main} function renamed (\code{-Dmain=ncclAppMain}) and linked with
the launcher, which provides the real \code{main}. A command such as
\code{./app --ranks 16 --local-ranks 8} then starts 16 ranks as 2 nodes of
8. In cooperative mode and with green contexts, the launcher runs each rank
as a thread of one process, and each thread sees its own \code{RANK} and
\code{LOCAL\_RANK}. In process-per-rank mode, the launcher starts one
process for each rank. The launcher also sets \code{NCCL\_COMM\_ID}, from
which the ranks derive their unique id, and maps every device number to
the single GPU.

The modes differ in how a collective call is launched. In cooperative mode,
one kernel runs every rank, so the ranks' calls must meet first. Each rank's
thread records its buffers and stream under a short lock, and the last rank
to arrive launches the collective for all of them. With green contexts and
with a process per rank, each rank launches its own kernel, as on a cluster.
In every mode, a call returns once its kernel is queued, as in NCCL, and
\code{NCCL\_ALGO} and \code{NCCL\_PROTO} select the algorithm and the
protocol. The unmodified nccl-tests binaries run on this layer.

\subsection{NCCL's device API}
\label{sec:design-devapi}
With the collectives so far, the host calls NCCL and NCCL launches its own
kernels. NCCL's \emph{device API} works the other way round. The
application writes its own kernel, and that kernel reads and writes the
buffers of other ranks directly, for example to fuse a computation with the
communication it needs. The device API groups ranks into \emph{teams}. An
\emph{LSA team} (load/store-accessible) is a set of ranks whose GPUs can
access each other's memory with ordinary loads and stores. On a cluster,
these are the GPUs connected by NVLink, which are usually the GPUs of one
node. A rank's \code{lsaRank} is its index in its team, and
\code{lsaSize} is the size of the team.

\smccl{} implements the LSA part of the device API. On a single GPU, every rank
could reach every other rank's memory, so \smccl{} could make all ranks one
team. Instead, it makes each node one LSA team, so that a kernel sees the
same team as on the cluster. With 16 ranks as 2 nodes of 8, ranks 0--7 form
one team and ranks 8--15 the other, and rank 11 has \code{lsaRank} 3 and
\code{lsaSize} 8.

The device API rests on three host calls, and \smccl{} implements each.
\code{ncclMemAlloc} allocates memory with CUDA's virtual memory management
(VMM). \code{ncclCommWindowRegister} registers a buffer of every rank of the
team as a \emph{window}. \smccl{} maps the team's buffers into one address
range, one after another at a fixed stride, so that a kernel finds the copy
of team member $i$ at the base address plus $i$ times the stride.
\code{ncclDevCommCreate} creates the device communicator that the kernel
receives, with its LSA barriers, which let the ranks of a team wait for each
other inside a kernel.

The device API works with one thread per rank, through the NCCL API in
cooperative mode, and with one process per rank. It has not been tested with
green contexts. In process-per-rank mode, the ranks exchange their
allocations as POSIX file descriptors over a Unix socket and map each
other's memory. NVIDIA's example \code{01\_rmsnorm\_lsa}, from its
\code{07\_kernel\_fusion} set, runs unchanged and passes NCCL's check. So does
NVIDIA's MoE library NCCL EP within a node~\cite{smccl-usecases}.
Multimem (NVLS) and GIN are not implemented.

\section{Implementation}
\label{sec:impl}

\paragraph{Source layout.} The device code and device-API headers are copied
verbatim from NCCL 2.32.3 (\code{third\_party/nccl}). A generator modeled on
NCCL's \code{generate.py} emits one source file per combination of collective,
reduction operator and data type, each wrapping \code{ncclKernelMain}. This
gives 514 kernels, which cover every NCCL data type, from int8 to fp8, and
every built-in operator (sum, prod, max, min and avg). As in NCCL, collectives
that only move bytes share kernels.
The host shim (\code{comm.cu}) computes topology, connectors, the channel
partition (NCCL's 32~KB minimum traffic per channel) and chunk sizes, and
uses NCCL's default thread counts. The host code of \smccl{} is small compared with the code
it reuses. It has about 3,300 lines in \code{csrc/} (the shim, the NCCL API
layer, the launcher, green contexts and the kernel generator) and 900 lines of
Python bindings and tensor-parallel layers. The device code copied from NCCL
has about 24,900 lines.

\paragraph{Kernel arguments.} Every NCCL kernel receives an argument block
of up to 4\,KB that describes its work, such as the communicator, the
channels to use and the operations to run. As \S\ref{sec:design-ranks}
explains, \smccl{} puts the blocks of all ranks of a launch in GPU memory,
4096 bytes apart. The host writes these blocks before each launch and copies
them to the GPU. The memory it uses for this is organized in \emph{slots}. A
slot is one staging area for the arguments of one launch. It consists of a
buffer in pinned host memory, a buffer of the same size in GPU memory, and a
CUDA event. The host writes the blocks into the pinned buffer and copies them
to the GPU buffer on the launch stream, and the kernel reads them from there.
The event records when the last kernel that read the slot has finished.

A single slot would not be enough, because a collective call returns before
its kernel has run. The next call must not overwrite arguments that a queued
kernel has yet to read. \smccl{} therefore keeps 16 slots and uses them in
turn. Before it reuses a slot, the host waits for the slot's event, which
has usually completed long before. The communicators split from one root
share these slots, because a fused launch (\S\ref{sec:design-fused}) can
contain ranks of several of them. Because the wait is on the slot's event,
not on a stream, the communicators can be used on different streams. A
training loop often repeats the same collective on the same buffers. If a
slot already holds exactly the blocks a launch needs, and was last used on
the same stream, the launch reads that slot directly and skips the copy.
When each rank launches its own kernel, as with green contexts and with a
process per rank, each rank has four slots of its own, so that ranks can
launch from their own threads or processes at the same time.

\paragraph{Aborts.} If a host-side wait times out, it sets a device abort
flag that NCCL's primitives poll, so a hung collective is torn down instead of
hanging the GPU.

\paragraph{Green contexts.} \smccl{} gives each rank its own set of SMs
with \code{cuDevSmResourceSplitByCount}, which splits the GPU's SMs into
equal groups. By default, the driver returns only groups in which a
thread-block cluster can run, that is, groups of SMs that can be
\emph{co-scheduled}. On both GPUs, these groups have 8 SMs each, and SMs that
do not fill such a group are left out. GB10, with 48 SMs, then offers only 4 groups
of 8 and leaves 16 SMs unused. B200, with 148 SMs, offers 15 groups of 8 and
leaves 28 unused. Four groups cannot hold 16 ranks. \smccl{} kernels do not
use thread-block clusters, so \smccl{} passes
\code{CU\_DEV\_SM\_RESOURCE\_SPLIT\_IGNORE\_SM\_COSCHEDULING}. The driver
can then build groups from any SMs, in steps of 2 SMs, and every SM can be
used. GB10 then offers 6 groups of 8 or 24 groups of 2, and B200 offers 18
groups of 8 or 74 groups of 2. \smccl{} gives every rank the largest group
size that still provides a group for each rank and at least one SM for each
of the rank's channels. With 16 ranks, each rank gets 2 SMs on GB10 and 8
SMs on B200.

\paragraph{Pitfalls.} On a cluster, each rank has a GPU of its own, so a
kernel that waits for a peer only waits for another GPU. On a single GPU, the
waiting kernel and the peer it waits for compete for the same GPU, and the
peer may be blocked by the waiting kernel itself. Each of the following four
deadlocks has this form. All four shaped the design of \smccl{}.

(1) \emph{Blocking CUDA calls.} When each rank launches its own kernel, rank
A's kernel may already be running and waiting for data from rank B, while
B's host thread has not yet launched B's kernel. If B's thread first calls a
CUDA function that waits for the GPU to finish its running work, such as
\code{cudaMalloc} on GB10, then B waits for A's kernel, and A's kernel waits
for B. Neither finishes. The ranks therefore meet at a counter on the host
and launch the parts of a collective together, so that every part is queued
before any rank makes another CUDA call. With green contexts, all ranks are
threads of one process, and a blocking call in any thread, such as the
application's \code{cudaMemcpy}, can wait for every rank's work. \smccl{}
therefore holds such calls until every part of the current collective has
been launched.

(2) \emph{Lazy module loading.} A \emph{module} is the unit in which the
CUDA driver loads GPU code. The device code of each compiled source file is
embedded in the program, and before any of its kernels can run, the driver
must load it onto the GPU. By default, CUDA loads a kernel's module at the
kernel's first launch, and that load waits until the kernels
that are already running have finished. If a rank launches a kernel for the
first time while a peer's kernel is running and waiting for that rank, the
load waits for the peer and the peer waits for the rank. The \smccl{}
launcher therefore sets \code{CUDA\_MODULE\_LOADING=EAGER} in every mode,
which loads all modules at startup.

(3) \emph{Shared hardware queues.} CUDA maps the streams of a process onto a
small number of hardware queues, 8 by default, and runs the work in one
queue in order. With more streams than queues, two streams share a queue. A
rank's kernel can then sit in a queue behind other work that waits for a
peer, while the peer waits for that rank's kernel, which never starts. With
green contexts, the launcher therefore raises the number of queues
with \code{CUDA\_DEVICE\_MAX\_CONNECTIONS=32}, so that the ranks' streams
rarely share one. This is the largest value that CUDA accepts for the variable.
With more than 32 streams in one process,
streams share queues again, so the fix is complete only while the process
uses at most 32 streams, for example 32 ranks with one stream each. Cooperative mode launches one kernel for all
ranks and needs no change. In process-per-rank mode, the launcher keeps the default of 8.
Each process then holds only one rank, and 8 queues are enough for its
streams. Setting 32 here would not only be unnecessary, it would break the
run. Under MPS, a single MPS server runs the work of every process, and it
sets up the queues of every process. When each of four processes asked
for 32 queues, the server on GB10 ran out of resources, and CUDA calls failed with an out-of-memory
error or a process could not connect to the server.

(4) \emph{Shared-memory carveout.} On each SM, the L1 cache and shared memory
share one block of on-chip memory, and CUDA chooses how much of it becomes
shared memory, the \emph{carveout}, to suit the kernels running on the SM.
A block that uses no shared memory leaves its SM with only a little shared
memory. In one benchmark, device-API kernels waiting in an LSA barrier
occupied every SM in this configuration. The peer's CUTLASS GEMM, which needs
about 64~KB of shared memory per block, then found no SM with enough shared
memory, and the waiting kernels waited for it forever. Kernels that wait for
peers now request the maximum shared-memory carveout, which leaves room for
another kernel's blocks on the same SM.

\paragraph{LL128.} NCCL's three protocols differ in how a receiver learns
that data has arrived. Simple writes a chunk of data and then advances the
connector's tail (\S\ref{sec:design-connectors}), with a memory fence in
between. LL (low latency) puts a 4-byte flag
next to every 4 bytes of data, in one 8-byte store that the hardware always
makes visible at once. The receiver needs no fence, but half of every store
is flag. LL128 extends this idea to a 128-byte line, which holds 120 bytes
of data and an 8-byte flag and is written by a group of threads together.
When the receiver sees the new flag, it reads the other 120 bytes of the
line without a fence. This is correct only if the hardware makes the whole
line visible at once, which the PTX memory model does not guarantee for
global memory. NCCL therefore enables LL128 by default only on architectures
and connections where NVIDIA has validated this behavior. On \smccl{}, the
line is written to and read from the same GPU's memory, which NCCL has not
validated. The collective tests pass with LL128 on GB10, and the TP layer
tests pass with LL128 on B200, but these tests cannot prove that a line is
never seen half-written.

\section{Fidelity model}
\label{sec:fidelity}

What does a run on \smccl{} reveal about the same program on a cluster?
Table~\ref{tab:fidelity} answers this for each aspect of a result.

\begin{table}[t]
\centering\small
\begin{tabular}{@{}p{0.36\columnwidth}p{0.57\columnwidth}@{}}
\toprule
Aspect & Fidelity \\
\midrule
Numerics: sharding, reduction order, algorithm and protocol effects &
  Same as NCCL, because the kernels, rings and trees are NCCL's \\
Control flow: ordering across communicators, deadlocks, dependencies &
  Same as a multi-GPU run \\
Absolute time & Not representative, because all ranks share a single GPU's SMs, L2 and memory bus \\
Relative time (comm.\ share, overlap gain, compute slowdown under comm.) &
  Indicative, to be checked in a future companion paper~\cite{smccl-usecases} \\
Device-API kernels that access peers' windows &
  Indicative when the kernel hides remote latency, but not representative
  of remote-load latency or link bandwidth \\
\bottomrule
\end{tabular}
\caption{This table lists what the results on \smccl{} represent.}
\label{tab:fidelity}
\end{table}

\paragraph{Numerics.} The launch mode changes how the kernels are launched,
but not the device code, so the numerics are the same in all three modes.
The reduction order depends on the algorithm (ring order,
tree shape, PAT schedule), the chunking and the protocol. \smccl{} reproduces
all three. The rings and trees come from the same node shape and from NCCL's
own tree construction, and the chunks and channels are divided by NCCL's
rules. There is one caveat. \smccl{} uses one ring per channel in rank order,
whereas NCCL searches the topology for its rings, so the bits can differ on a
real system whose rings are in a different order. Loading the rings a real system uses, from the
graph NCCL dumps with \code{NCCL\_GRAPH\_DUMP\_FILE}, would close this gap and
is future work.

\paragraph{Relative time.} A future companion paper~\cite{smccl-usecases}
will compare design variants on \smccl{} with the same variants on real NCCL
on up to 8 B200s. The variants cover tensor, sequence and pipeline
parallelism, Async TP, Async TP fused into a GEMM, and MoE expert
parallelism.

\paragraph{Time.} All ranks share one memory system, so bandwidth does not
grow with the number of ranks. Links between nodes are as fast as links inside
a node, and there is no proxy, NVLS or CollNet. A peer's window is local
memory, so a kernel that loads from or stores to peers sees neither NVLink's
latency nor its bandwidth. Section~\ref{sec:eval-bw}
shows where \smccl{}'s bandwidth matches NCCL's, and why it falls behind at
high channel counts.
A model of network links is future work.

\section{Evaluation}
\label{sec:eval}

This paper asks four questions about \smccl{}. Is \smccl{} correct (\S\ref{sec:eval-correct})? How
does its latency compare with NCCL on real GPUs (\S\ref{sec:eval-lat})? What
are the limits of one SM, HBM and NVLink (\S\ref{sec:eval-calib}), and how
close do both libraries come to them (\S\ref{sec:eval-bw})? And what does
fusing the group call of a split gain (\S\ref{sec:eval-fuse})?
Section~\ref{sec:usecases} then uses \smccl{} on real parallel programs.

\paragraph{Setup.} The experiments use two kinds of GPU. The first is a
local GB10, which has 48 SMs (sm\_121) and LPDDR5x memory. The second is the
B200, which has 148 SMs and HBM3e memory, rented on Modal.

Each comparison runs real NCCL and \smccl{} with the same number of ranks.
NCCL 2.32.3, from the \code{nvidia-nccl-cu13} package, runs on 2 or 4 B200s
in one node, with one rank per GPU and one process per rank. NVLink SHARP is
turned off, because \smccl{} does not implement it. \smccl{} runs all ranks
of a comparison on a single B200, each rank on its own set of SMs. Where NCCL runs
4 ranks on 4 GPUs, for example, \smccl{} runs 4 ranks on a single GPU. Unless a
result names its launch mode, \smccl{} runs in cooperative mode.

NCCL's ranks exchange data over NVLink
through NCCL's P2P transport, which NCCL's log reports as
\code{P2P/CUMEM}. With the P2P transport, each connector links two GPUs, a sender and a
receiver, and its buffers sit in the memory of one of them, usually the
receiver. The buffers are mapped into the other GPU's address space, so a
kernel writes directly into its peer's memory over NVLink, with no copy
through the host. With more than two ranks, NCCL creates one connector for
each directed link that its algorithms use. In a ring of 4 ranks, for
example, GPU~1 holds the buffers of the link $0 \to 1$, and GPU~0 maps them.
Each GPU therefore holds the buffers of its incoming links and maps those of
its outgoing links. \S\ref{sec:design-connectors} gives \smccl{}'s
connectors the same layout. \code{CUMEM} means that NCCL allocates these
buffers with CUDA's virtual memory management (VMM) API, starting with
\code{cuMemCreate}, instead of with \code{cudaMalloc}.

The two allocation paths differ as follows. \code{cudaMalloc} does three
things in one call: it reserves a range of virtual addresses, allocates
physical memory and maps the memory into the range. The driver chooses the
address, and the steps cannot be separated. Another process on the same
node can open the allocation through a CUDA IPC handle
(\code{cudaIpcGetMemHandle} and \code{cudaIpcOpenMemHandle}). The VMM API
splits these steps into separate calls. \code{cuMemCreate} allocates
physical memory, \code{cuMemAddressReserve} reserves an address range,
\code{cuMemMap} maps the memory into the range, and \code{cuMemSetAccess}
grants access to chosen GPUs. A program can therefore place several
allocations side by side in one address range, or grow an allocation in
place. It can also export the physical memory as a shareable handle, either
a POSIX file descriptor, which it sends to another process over a Unix
socket, or a fabric handle, which works across the nodes of a multi-node
NVLink system. NCCL needs these properties for symmetric windows, NVLink
SHARP and multi-node NVLink. \smccl{} uses both paths. Its connector memory
in process-per-rank mode comes from \code{cudaMalloc} and CUDA IPC
(\S\ref{sec:design-connectors}). Its device-API windows come from the VMM
API (\S\ref{sec:design-devapi}), because a window maps the buffers of all
ranks of a team at a fixed stride in one address range.

Both libraries are driven by the same program, \code{examples/nccl\_perf.cu},
with the same settings. NCCL normally lets its tuner choose the algorithm,
the protocol and the number of channels for each call. Here, all three are
fixed on both sides, with \code{NCCL\_ALGO}, \code{NCCL\_PROTO} and
\code{NCCL\_MIN\_CTAS} and \code{NCCL\_MAX\_CTAS}, so that both libraries run
the same algorithm and differences do not come from the tuner. Each reported
time is the mean over 20 calls, after 5 warm-up calls, taken from the
slowest rank. The message size and the two bandwidths follow the
definitions of nccl-tests. The algorithm bandwidth (algbw) is the message
size divided by the time. The bus bandwidth (busbw) scales algbw by a factor
that depends on the collective and the rank count, $2(n-1)/n$ for
all-reduce, so that it can be compared with the bandwidth of a link.

\subsection{Correctness}
\label{sec:eval-correct}
\begin{itemize}
\item \code{test\_collectives.py} checks 1142 cases against torch and numpy
  through the Python bindings, with no failures. The shapes (nRanks, nChannels, localRanks) range from
  (1,1,1) to (48,1,8) and include one rank per node. The counts range from 1
  to $4\text{M}+5$ elements.
\item This work tested every data type (12) with every built-in operator (5) on
  all-reduce, reduce-scatter and reduce, and every data type on all-gather and
  broadcast.
\item The NCCL API layer passes 63 runs in cooperative mode: 9 shapes from 1
  to 24 ranks, each with 7 \code{NCCL\_ALGO} and \code{NCCL\_PROTO} settings.
  The runs include a group call that different ranks issue in different
  orders, and splits by node and by localRank. With green contexts, the same
  test, extended with point-to-point and a pipeline, passes 64 of 64 runs at 2, 4 and 8 ranks
  on B200.
\item The unmodified nccl-tests 2.22.0 run on \smccl{} with a process per
  rank under MPS. With \code{-c 1}, nccl-tests checks every result against a
  reference and counts the wrong elements in its \code{\#wrong} column. That
  count is 0 in every run. On GB10, the runs cover the five collectives from
  8~B to 128~MB with 8 ranks on one node and with 16 ranks as 2 nodes of 8,
  and every data type with every built-in operator with 8 ranks as 2 nodes
  of 4. On B200, they cover 36 runs with 8 ranks, from 8~B to 512~MB.
\end{itemize}

\subsection{Small messages: latency}
\label{sec:eval-lat}
Table~\ref{tab:lat} shows the time of one \code{ncclAllReduce} call for an
8-byte all-reduce with 2 ranks, Ring/LL and 8 channels. The time is the
duration of the call on the host, from entering \code{ncclAllReduce} to its
return. Both NCCL and \smccl{} mark each call with an NVTX range, which
Nsight Systems records. All rows of the table ran in the same Modal
container, so on the same machine, with NCCL on 2 of its B200s and \smccl{}
on one. The rows ran in 3 rounds, and the order of the rows changed from
round to round, so that no setup always ran first. With a process per rank
under MPS, \smccl{} is faster than NCCL. Each call is one meeting in shared
memory and one kernel launch on the caller's stream, and the ``transfer''
never leaves the GPU. In cooperative mode and with green contexts, all
ranks are threads of one process, and each call includes a host rendezvous:
the threads of all ranks meet at a counter in host memory before the
collective is launched (\S\ref{sec:impl}). In cooperative mode, the last
thread to arrive launches one kernel for all ranks. With green contexts,
every rank launches its own kernel once all have arrived. CUDA events then
order each rank's stream after the launch. The wait for the slowest thread
and these extra events dominate the time of a small call.

\begin{table}[t]
\centering\small
\begin{tabular}{@{}lrrr@{}}
\toprule
Setup (B200) & median & avg & sd \\
\midrule
NCCL, 2 processes, 2 GPUs & 13.23 & 13.82 & 2.35 \\
\smccl{}, cooperative kernel & 14.41 & 17.15 & 7.33 \\
\smccl{}, green contexts & 28.76 & 27.78 & 8.90 \\
\smccl{}, process per rank (MPS) & \textbf{7.76} & 8.81 & 3.37 \\
\smccl{}, process per rank + green & 11.72 & 12.14 & 1.61 \\
\bottomrule
\end{tabular}
\caption{This table shows the time of an 8-byte all-reduce in $\mu$s per call. Each row
covers 120 calls: 20 timed calls per rank, after warm-up, with 2 ranks, in 3
rounds.}
\label{tab:lat}
\end{table}

\begin{figure}[t]
\centering
\includegraphics[width=\columnwidth]{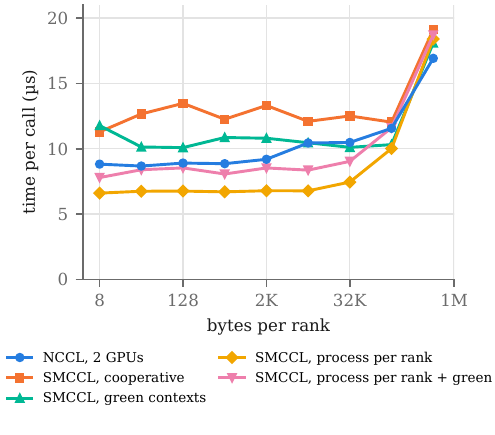}
\caption{This figure shows the all-reduce time per call for each size on B200. All runs
use 2 ranks, Ring/LL and 8 channels. NCCL runs on two GPUs. \smccl{} runs on
a single GPU in four launch configurations.}
\label{fig:latency}
\end{figure}

This work also swept 36 configurations, covering all-reduce, all-gather and
reduce-scatter with 2 and 4 ranks, the Simple, LL and LL128 protocols, and 8
and 32 channels. Relative to NCCL, the geometric mean of \smccl{}'s 8-byte
time is 0.89 with a process per rank, which is faster than NCCL in 30 of the
36 configurations. It is 1.21 for the cooperative kernel and 1.42 with green
contexts. Fig.~\ref{fig:latency} shows one configuration over sizes up to
1~MB. With a process per rank, \smccl{} is faster than NCCL up to 128~KB (10.0
against 11.6~$\mu$s). From 512~KB on, where the transfer itself dominates, it
is slower (18.4 against 16.9~$\mu$s).

\subsection{Calibration: the limits of one SM, HBM and NVLink}
\label{sec:eval-calib}

To explain where each library's bandwidth goes, this work first measured how
much data the SMs can move. The measurement uses a probe kernel written for this work
(\code{tests/membw\_probe.cu}). It moves data with the same PTX load and store
instructions used in NCCL's kernels, the 16-byte \code{ld.volatile.global.v2.b64} loads and
\code{st.global.v2.b64} stores that NCCL issues in \code{op128.h}, so the
bandwidth it measures is the bandwidth available to NCCL's kernels. Each CTA has 512 threads
and runs on its own SM. Each thread issues $U$ loads, then $U$ stores of the
loaded data, as NCCL's \code{reduceCopyPacks} does. $U$ defaults to NCCL's
\code{COLL\_UNROLL} (8 on B200, 6 on GB10). Buffers are 1~GiB, far larger than
the 126~MB L2 cache, so the traffic reaches HBM. The probe runs four
operations: load only, store only, copy (one load and one store per byte) and
reduce (two loads, one store). It runs them over four paths: \emph{local}
(what \smccl{} does), \emph{peer\_write} (read locally and write to the next
GPU over NVLink, as NCCL's sends do), \emph{peer\_read}, and \emph{ring}
(every GPU writes to the next one at the same time). It also records the SM
clock during each launch. The clock is 1960~MHz on B200 and 2411~MHz on GB10,
and it stays steady under load. This paper reports the median of 3 rounds, which agree within 2\%.

\paragraph{One SM.} Table~\ref{tab:sm} shows one CTA's rate in bytes per SM
clock. \emph{Stores} are limited to 32~bytes per clock on both GPUs at every
unroll, even when every store writes the same constant. This is a limit on how
fast the SM drains stores, not a limit of the memory behind it. \emph{Loads} are limited by their round trip
instead. With 32, 64 and 128~KiB in flight per CTA, they reach 54, 95 and
151~GB/s on B200, which implies a round trip of 0.6--0.9~$\mu$s. On GB10,
loads stop at 32~bytes per clock, like stores. In a \emph{copy}, loads and
stores share the SM. One B200 CTA copies 48.4~GB/s, which is less than either
loads alone (94.8) or stores alone (62.8). Neither
double buffering (48.5~GB/s) nor more loads in flight ($U=16$: 48.4) helps,
and warp specialization, with half the warps loading into shared memory and
half storing, is 2.3$\times$ slower (20.8~GB/s). A copy moves about the same
number of bytes per clock on both GPUs (24.7 and 25.2), so the difference in
GB/s comes from the clock.

\begin{table}[t]
\centering\small
\begin{tabular}{@{}lrr@{}}
\toprule
One CTA, local & B200 & GB10 \\
\midrule
stores alone ($U$ = 4, 8, 16) & \textbf{32.0} (62.7) & \textbf{32.0} (77.1) \\
loads alone, $U=4$ & 28.4 (55.7) & 26.4 (63.7) \\
loads alone, $U=8$ & 51.2 (100.4) & 32.0 (77.1) \\
loads alone, $U=16$ & 83.2 (163.1) & 31.6 (76.3) \\
copy, $U=8$ (bytes copied) & 24.7 (48.4) & 25.2 (60.7) \\
reduce, $U=8$ (bytes produced) & 19.8 (38.7) & 16.0 (38.5) \\
\bottomrule
\end{tabular}
\caption{This table shows one SM's rate in bytes per SM clock. The numbers in
brackets are in GB/s.}
\label{tab:sm}
\end{table}

\paragraph{A cost model for one SM.} Suppose that a loaded byte costs the SM
$1/L$ and a stored byte costs it $1/S$, in seconds per GB. Then the copy and
reduce rates of one CTA at $U=8$ give
\[
\tfrac{1}{48.3} = \tfrac{1}{L} + \tfrac{1}{S},\qquad
\tfrac{1}{38.7} = \tfrac{2}{L} + \tfrac{1}{S},
\]
so $L = 195$ and $S = 64.2$~GB/s.
$S$ matches the rate of stores alone. $L$ is about twice the latency-bound
load rate, because in a copy about half of each load's wait hides behind the
stores. A stored byte thus costs the SM about 3$\times$ as much as a loaded
one. Let \emph{loads} and \emph{stores} be the numbers of loads and stores
per byte sent, counted from NCCL's ring steps (\S\ref{sec:eval-bw}). Then $C$
channels reach
\begin{equation}
\mathrm{busbw} = \frac{C}{\mathit{loads}/L + \mathit{stores}/S}.
\label{eq:ls}
\end{equation}

\begin{figure*}[t]
\centering
\includegraphics[width=\textwidth]{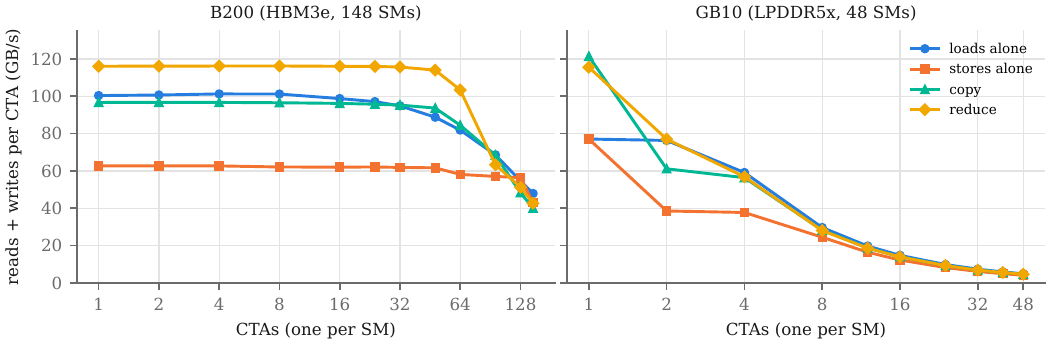}
\caption{This figure shows reads plus writes per CTA for each CTA count. The copy uses
the local path and $U=8$. On B200, the total bandwidth grows in proportion
to the number of CTAs up to about 48 CTAs and peaks at 96. On GB10, the
memory is saturated from 4 CTAs.}
\label{fig:calib}
\end{figure*}

\paragraph{Global memory.} Table~\ref{tab:hbm} and Fig.~\ref{fig:calib} show
what happens as more CTAs run on a single GPU. On B200, the total bandwidth grows in proportion to the number of CTAs up to
about 48 CTAs. At 48 CTAs, each CTA still moves 94~GB/s, almost as much as a
CTA running solo (97~GB/s). Beyond 48 CTAs, the CTAs begin to compete for
HBM. The total still grows, but more slowly, and the bandwidth of each CTA
falls, to 85~GB/s at 64 CTAs and 68~GB/s at 96. The total peaks at 6.6~TB/s
of reads plus writes with 96 CTAs, which is about 80\% of the rated 8~TB/s.
With more CTAs, it falls again, to 5.9--6.3~TB/s with all 148 SMs.
Loads alone reach 7.1~TB/s. A copy reads one byte for each byte it writes, and a reduce reads two. Both
reach almost the same bandwidth, counted as reads plus writes. Reads and
writes therefore draw on a single HBM bandwidth. HBM does not provide one
bandwidth for reads and a separate one for writes. GB10's LPDDR5x
behaves differently. One CTA already moves 121~GB/s of reads plus writes, and
from 4 CTAs on, the memory is saturated at about 225~GB/s for copies,
237~GB/s for reads alone and 197~GB/s for writes alone. Every further CTA only
divides that bandwidth among more SMs. The low ceiling follows from the memory
itself, since GB10's LPDDR5x is rated at 273~GB/s. It does not explain one
step in Table~\ref{tab:hbm}. Two CTAs move 122~GB/s, no more than one CTA,
although they are far below the ceiling, and only four CTAs reach it.

\begin{table}[t]
\centering\small\setlength{\tabcolsep}{3.2pt}
\begin{tabular}{@{}lrrrrrrrr@{}}
\toprule
\multicolumn{9}{@{}l}{B200 (HBM3e, 148 SMs)} \\
CTAs & 1 & 8 & 16 & 32 & 48 & 64 & 96 & 148 \\
GPU, TB/s & 0.10 & 0.77 & 1.54 & 3.05 & 4.50 & 5.41 & \textbf{6.57} & 5.92 \\
CTA, GB/s & 97 & 97 & 96 & 95 & 94 & 85 & 68 & 40 \\
\midrule
\multicolumn{9}{@{}l}{GB10 (LPDDR5x, 48 SMs)} \\
CTAs & 1 & 2 & 4 & 8 & 16 & 32 & 48 & \\
GPU, GB/s & 121 & 122 & \textbf{226} & 226 & 225 & 223 & 224 & \\
CTA, GB/s & 121 & 61 & 56 & 28 & 14 & 7 & 5 & \\
\bottomrule
\end{tabular}
\caption{This table shows the global memory traffic of a copy for each CTA count, on
B200 and GB10. The traffic is reads plus writes. The copy uses the local path
and $U=8$.}
\label{tab:hbm}
\end{table}

\paragraph{NVLink.} Table~\ref{tab:nvlink} shows the bandwidth over NVLink
for each CTA count. Stores are posted, which means the SM does not wait for
them, so one CTA writes to a peer GPU at its local rate (62.8~GB/s).
Crossing NVLink therefore costs a store nothing until the link is busy. From
32 CTAs on, writes reach about 715~GB/s to one peer and about 700~GB/s in a
ring, which is 78--79\% of the rated 900~GB/s per direction (18 links of
50~GB/s each).\footnote{On these GPUs, \code{nvidia-smi nvlink -s} reports 18
links at 53.125~GB/s each, or 956~GB/s per direction. This is the raw rate
of the links. NVIDIA's rating of 50~GB/s per link most likely excludes the
encoding and protocol overhead of the link.} Loads behave
differently. A load sends a request over NVLink to the peer's memory, and
the thread must wait until the data comes back. Each of a CTA's 512 threads
issues $U$ loads of 16 bytes and then waits for them, so a CTA waits for at
most 32~KiB at a time with $U=4$, and 128~KiB with $U=16$. It requests more
data only after earlier data has arrived. With $U=4$, one CTA reads
15.6~GB/s from a peer, which means that each 32~KiB takes about 2.1~$\mu$s
to arrive. With $U=8$ and $U=16$, the same calculation gives 2.2 and
2.3~$\mu$s. A round trip over NVLink therefore takes about 2~$\mu$s,
against 0.6--0.9~$\mu$s to local memory. On \smccl{}, every peer's memory is
local, so a kernel does not see this latency (\S\ref{sec:fidelity}). Reads reach about 780~GB/s, but filling the link takes 16 CTAs with
$U=16$ and 64 CTAs with $U=4$. Between 16 and 48 CTAs, the bandwidth of
writes does not grow steadily. At 24 CTAs, for example, a copy to one peer
moves 640~GB/s, less than the 699~GB/s at 16 CTAs and the 711~GB/s at 32.
This dip was observed in multiple runs.

\begin{table}[t]
\centering\small\setlength{\tabcolsep}{2.6pt}
\begin{tabular}{@{}lrrrrrrrrr@{}}
\toprule
CTAs & 1 & 8 & 16 & 24 & 32 & 48 & 64 & 96 & 148 \\
\midrule
Peer write, stores & 63 & 501 & 672 & 664 & 715 & 707 & 716 & 708 & 712 \\
Peer write, copy & 48 & 386 & 699 & 640 & 711 & 706 & 715 & 708 & 711 \\
Ring, stores & 63 & 501 & 590 & 617 & 709 & 680 & 691 & 699 & 703 \\
Ring, copy & 48 & 386 & 574 & 598 & 677 & 659 & 672 & 695 & 694 \\
Peer read, $U=4$ & 16 & 123 & 243 & 357 & 472 & 680 & 757 & 768 & 775 \\
Peer read, $U=8$ & 30 & 233 & 454 & 656 & 757 & 767 & 776 & 778 & 765 \\
Peer read, $U=16$ & 57 & 426 & 749 & 772 & 776 & 781 & 781 & 781 & 780 \\
\bottomrule
\end{tabular}
\caption{This table shows the bandwidth over NVLink on B200, in GB/s in one
direction per GPU, for each CTA count. Peer write and ring write to the next
GPU; peer read loads from it. Writes use $U=8$. Each value is the median of
3 rounds.}
\label{tab:nvlink}
\end{table}

\paragraph{The model predicts the collectives.} Fitted on one local CTA,
Eq.~\eqref{eq:ls} predicts the probe's peer and ring copies and its peer
reduce at 8 CTAs over NVLink within 1\%. Table~\ref{tab:ls} applies it to the
ring collectives at 8 channels, where neither HBM nor NVLink is the limit.
NCCL reaches 90--94\% of the prediction in every case. The remaining
6--10\% is the same for every collective, which is consistent with a per-step
protocol cost for flags, fences and waits. \smccl{} reaches 90--95\% with 2 ranks, the same as
NCCL, and 84--91\% with 4, when its 32 CTAs begin to share one HBM. The
differences between collectives come from their store counts. With 2 ranks,
all-gather makes 3 stores per byte sent and reduce-scatter makes 2, so
all-gather is slower for the same total traffic.

\begin{table}[t]
\centering\small
\begin{tabular}{@{}lrrrrr@{}}
\toprule
Coll. & n & ld/st & pred. & NCCL & \smccl{} \\
\midrule
all\_reduce & 2 & 2/2 & 193 & 178 & 176 \\
all\_gather & 2 & 2/3 & 140 & 129 & 134 \\
reduce\_scatter & 2 & 3/2 & 172 & 155 & 155 \\
all\_reduce & 4 & 1.67/1.67 & 232 & 217 & 201 \\
all\_gather & 4 & 1.33/2.33 & 185 & 174 & 168 \\
reduce\_scatter & 4 & 2.33/1.33 & 244 & 222 & 206 \\
\bottomrule
\end{tabular}
\caption{This table compares the predicted (Eq.~\ref{eq:ls}) and the measured asymptotic
busbw in GB/s. All runs use 8 channels and Ring/Simple on B200. The ld and st
columns give the loads and stores per byte sent.}
\label{tab:ls}
\end{table}

\paragraph{What this means for \smccl{}.} NCCL and \smccl{} run the same
loop on the same SMs, so each CTA has the same per-SM limit. NCCL runs
$\mathit{nChannels}$ CTAs on each GPU, but \smccl{} runs
$\mathit{nRanks}\times\mathit{nChannels}$ CTAs on a single GPU. As long as
that number stays in the range where each CTA still moves data at the rate
of a CTA running solo, about 48 CTAs on B200 and 4 on GB10, \smccl{}
reproduces NCCL's bandwidth per rank. Beyond that range, the two libraries
meet different limits. \smccl{}'s CTAs share a single GPU's HBM, while
NCCL's CTAs are limited by NVLink. Whichever limit is lower decides which
library is faster. Section~\ref{sec:eval-bw} shows all three cases: a match
at 16 CTAs, \smccl{} ahead at 64 CTAs, where NVLink limits NCCL, and NCCL
ahead at 128 CTAs, where HBM limits \smccl{}.

\subsection{Large messages: bandwidth}
\label{sec:eval-bw}
Table~\ref{tab:bw} compares busbw at 128~MiB. All cases ran in one container
with four B200s. This paper reports the median of 3 rounds, which agreed within 1\%.

\begin{table}[t]
\centering\small
\begin{tabular}{@{}lrrrrr@{}}
\toprule
Coll. & n & ch & NCCL & \smccl{} & ratio \\
\midrule
all\_reduce & 2 & 8 & 174.3 & 173.2 & 0.99 \\
all\_reduce & 2 & 32 & 499.4 & 530.6 & 1.06 \\
all\_reduce & 4 & 8 & 210.4 & 195.4 & 0.93 \\
all\_reduce & 4 & 32 & 556.3 & 445.8 & 0.80 \\
all\_gather & 2 & 32 & 392.5 & 409.9 & 1.04 \\
all\_gather & 4 & 32 & 483.2 & 401.7 & 0.83 \\
reduce\_scatter & 2 & 32 & 374.2 & 451.8 & 1.21 \\
reduce\_scatter & 4 & 32 & 476.7 & 407.0 & 0.85 \\
\bottomrule
\end{tabular}
\caption{This table shows the busbw in GB/s at 128~MiB with Ring/Simple on B200. NCCL
runs on $n$ GPUs. \smccl{} runs $n$ ranks on a single GPU.}
\label{tab:bw}
\end{table}

\paragraph{A traffic model.} For an out-of-place ring all-reduce with $n$ ranks,
NCCL's steps (\code{runRing} in \code{all\_reduce.h}) read and write
$(6n-4)c$ bytes for every $2(n-1)c$ bytes sent. Each byte of busbw therefore
costs $f=(3n-2)/(n-1)$ bytes of memory traffic per rank. For all-gather and
reduce-scatter, $f=(3n-1)/(n-1)$. Appendix~\ref{app:traffic} derives
both factors. On \smccl{}, all $n$ ranks load the same
GPU, which therefore carries $n f \cdot \mathrm{busbw}$. This traffic can
be compared with the ceilings of \S\ref{sec:eval-calib}. At 4 ranks and 32 channels,
\smccl{} moves 6.1--6.3~TB/s through its single GPU at its asymptotic rate, which
is the HBM ceiling. In the same case, NCCL sends 540--627~GB/s per GPU, which
is 77--90\% of the NVLink ceiling (Table~\ref{tab:nvlink}).

\paragraph{Findings.}
(1) At 8 channels with 2 ranks, the two libraries match (0.99--1.04),
because on both of them each SM gets close to the per-SM limit of \S\ref{sec:eval-calib}. (2) At 32
channels with 2 ranks, \smccl{} is 4--21\% faster. Crossing NVLink costs NCCL
17--29\% of its bound when the link is 58--90\% busy, while \smccl{}'s stores
stay local. Results
vary by about 5\% from machine to machine, so ratios within 5\% of 1 are
ties. (3) At 32 channels with 4 ranks, NCCL is faster (0.80--0.85),
because \smccl{}'s 128 CTAs reach the HBM ceiling of about 6~TB/s, a load
that NCCL spreads over four GPUs. So \smccl{}'s bandwidth equals NCCL's as long as a single
GPU's memory can carry all ranks' traffic. Beyond that point it simulates
memory bandwidth, not links (Fig.~\ref{fig:calib}).

\subsection{Fused group calls}
\label{sec:eval-fuse}
Section~\ref{sec:design-fused} describes how \smccl{}, in cooperative mode,
fuses the collectives of a group call on several communicators into a single
launch. This experiment measures what the fusion saves. It runs on GB10 with
8 ranks as 2 nodes of 4. A split by node gives two communicators, \{0--3\}
and \{4--7\}, the TP communicators of this layout. Each communicator then runs
an all-reduce of the same size, with Ring/LL.

The experiment runs the two all-reduces in two ways. In the \emph{fused}
case, they are issued in one group call, and \smccl{} runs both in one
launch. In the \emph{separate} case, each communicator gets a launch of its
own, and the two launches run one after the other. Table~\ref{tab:fuse} shows the time for both all-reduces. At 1
and 4~MB per rank, fusion halves the time, because the two all-reduces run
at the same time on different SMs instead of one after the other. At 32~KB,
fusion saves only 3~$\mu$s, about the cost of the second launch, because
fixed per-call costs dominate at this size.

\begin{table}[t]
\centering\small
\begin{tabular}{@{}lrr@{}}
\toprule
Size per rank & fused ($\mu$s) & separate ($\mu$s) \\
\midrule
32 KB & 25.7 & 28.9 \\
1 MB & 209 & 414 \\
4 MB & 997 & 1907 \\
\bottomrule
\end{tabular}
\caption{This table shows the time of an all-reduce on the two communicators
of a split by node on GB10. The split has 8 ranks in 2 nodes of 4, and the
all-reduce uses Ring/LL.}
\label{tab:fuse}
\end{table}
\subsection{Point-to-point}
\label{sec:eval-p2p}
\smccl{} also runs NCCL's point-to-point kernel (\code{sendrecv.h})
unchanged. Applications reach it through \code{ncclSend} and \code{ncclRecv},
and through the all-to-all, gather and scatter built on them. \smccl{} splits
each transfer over the channels as NCCL does. Point-to-point was tested by sending random bytes between ranks and
checking that every byte received matches the byte sent. The test covers a
ring, in which each rank sends to both neighbors (2--16 ranks, 1000~B to
4~MB per transfer), and an all-to-all of 16 ranks with a different size for
each pair (1~B to 200~KB). It also covers a pipeline chain, repeated calls
and buffers at odd offsets. On B200, a
128~MB send between neighboring ranks reaches 136--165~GB/s, against
167--322~GB/s on NCCL. An all-to-all reaches 110--141~GB/s, against
294--489~GB/s. As with collectives, the reason is that a single GPU's memory
needs to support all ranks' traffic.

Point-to-point works in all three launch modes
(Table~\ref{tab:mapping}). In cooperative mode, one call lists the transfers of
all ranks, and a single kernel launch performs them. With the NCCL API in this mode, every rank
must join each send and receive. That does not fit a pipeline, in which only
the two ranks of a send-receive pair take part. In process-per-rank mode
(MPS), each rank starts its own transfers. Only the two ranks that exchange data take part, as
in NCCL. With green contexts, each rank also starts its own transfers, on its
own SMs. Because the ranks share one process, the two ranks that exchange data first
wait for each other on the host and then launch together. The other ranks
need not take part, so a pipeline works in this mode as well.
Section~\ref{sec:eval-pp} builds pipeline parallelism on point-to-point.

\section{Use cases}
\label{sec:usecases}

This section describes an example of how \smccl{} was used to develop
and debug distributed compute code on a single GPU. This work trained a GPT with
tensor and data parallelism (\S\ref{sec:eval-gpt}), and split it into a
pipeline with Megatron's 1F1B schedules (\S\ref{sec:eval-pp}). The TP$\times$DP
model matches the same model trained on a single GPU without parallelism,
within fp32 rounding. The pipeline's loss and gradients are fp32
bit-identical to those of real NCCL on 2, 4 and 8 B200s. A future companion paper~\cite{smccl-usecases}
will go further into topics such as sequence parallelism, Async TP,
communication fused into a GEMM through NCCL's device API, and MoE expert
parallelism, all built on \smccl{}. It will also check, on up to 8 B200s, how well a single GPU predicts
which design is faster.
Section~\ref{sec:usecases-other} lists other uses.

\subsection{Training a GPT with TP $\times$ DP}
\label{sec:eval-gpt}
\paragraph{Model and layout.} This work used a GPT-style decoder at
nanoGPT~\cite{nanogpt} scale, laid out for the most common system shape, with
8 GPUs per node connected by NVLink and the nodes connected by NICs. Two
such nodes give 16 ranks. Splitting the root communicator by node gives the
two TP communicators \{0--7\} and \{8--15\}. Splitting it by localRank gives
the eight DP communicators \{0,8\}, \dots, \{7,15\}. The attention and MLP
blocks use Megatron's column- and row-parallel layers~\cite{megatron}, which
are written as autograd functions over \smccl{} collectives.

\paragraph{Cooperative mode.} The layout above runs in cooperative mode, in
which one process holds the tensors of all 16 ranks. Every tensor has a
leading rank dimension of size 16, and row $r$ holds the data of rank $r$.
A matrix multiply on such a tensor computes the result for all 16 ranks in
one batched kernel, rather than in 16 kernels, one per rank. Each collective
is one group call of \smccl{}'s Python bindings, not to be confused with
an \code{ncclGroupStart}/\code{ncclGroupEnd} pair. The group call covers all
communicators of a split: a TP all-reduce covers both TP communicators, and
a DP all-reduce covers all eight DP communicators. \smccl{} fuses each group
call into one launch of 16 ranks (\S\ref{sec:design-fused}). A training
step issues 27 such group calls: 12 TP all-reduces in the forward pass, 12
in the backward pass, and 3 for the DP gradient buckets.
Figure~\ref{fig:stacks}(a) in Appendix~\ref{app:stacks} shows the call stack of
one of them, from the model's Python code to NCCL's ring.

\paragraph{The other two modes.} With green contexts, the model code is the
same, but each rank launches its own kernel for each collective. With a
process per rank, each process holds only the tensors of its rank and calls
\code{ncclAllReduce} on its TP or DP communicator through the NCCL API, as an
ordinary NCCL program does. Table~\ref{tab:stacks} compares the call stacks of
the three modes.

\paragraph{fp32.} The reference is the same model on a single GPU without
parallelism. After step 1, every gradient of the TP$\times$DP run matches the
reference within $2.5\times10^{-6}$ of the gradient's largest value, which is
fp32 rounding error. Adding numbers in a different order changes fp32
rounding, and Adam amplifies these differences over many steps. To measure
how large such differences normally get, a second run on a single GPU
computes each step's gradient from two half batches and averages them, as DP
does. Over 100 Adam steps, the TP$\times$DP run stays within 10$\times$ that
run's distance from the reference, in both loss and weights. This holds in
all three launch modes, on both GB10 and B200.

\paragraph{bf16.} This work used Megatron's mixed-precision scheme, with bf16
parameters, activations and TP collectives, fp32 main parameters, and the DP
all-reduce in fp32. The bf16 TP$\times$DP run is compared with the fp32
reference. bf16 rounding alone moves any run away from that reference, so
the yardstick is two bf16 runs on a single GPU without parallelism: one on
the full batch, and one that averages two half batches, as DP does. The loss
curve, the step-1 gradients and the weights after 100 steps stay within
3$\times$ the larger of the two runs' distances from the fp32 reference. The
final loss is 2.784--2.785, against 2.791 for the fp32
reference.

\paragraph{Reduction error.} Because \smccl{} reproduces NCCL's reduction
order, it can measure how each algorithm affects the accuracy of a bf16
all-reduce (Table~\ref{tab:rederr}). In this experiment, each rank holds 4M
values drawn from N(0,1) and rounded to bf16. The reference is the sum of all
ranks' values, computed in fp64 by PyTorch on the same GPU, without an
all-reduce. Each row of the table compares one bf16 result with this
reference. The first row rounds the fp64 sum once to bf16. Every bf16 result
must be rounded at least once, so this row is the lower bound. The second row
adds the ranks' values one after another in bf16, also in PyTorch, and rounds
after every addition. The last two rows are \smccl{} all-reduces with NCCL's
ring and tree algorithms, which also reduce in bf16 and round at every step.
Ring is exactly as accurate as the sequential sum, because it also adds the
ranks' values in a chain over all ranks. The tree is also a chain inside each node, so it helps only across
nodes, where its chains are shorter. The protocol never changes the result.

\begin{table}[t]
\centering\small
\begin{tabular}{@{}lrr@{}}
\toprule
Method & 8 ranks & 16 ranks (2$\times$8) \\
\midrule
fp64 sum, rounded once to bf16 & 1.66e-3 & 1.66e-3 \\
sequential in bf16 & 3.68e-3 & 5.03e-3 \\
ring (Simple, LL, LL128) & 3.68e-3 & 5.03e-3 \\
tree (Simple, LL, LL128) & 3.68e-3 & 4.10e-3 \\
\bottomrule
\end{tabular}
\caption{This table shows the RMS relative error of a bf16 all-reduce
against the sum of all ranks' values, computed in fp64 by PyTorch without an
all-reduce. Each rank has 4M values from N(0,1). The first row is the lower
bound, the fp64 sum rounded once to bf16. The second row adds the ranks'
values one after another in bf16. The ring and tree rows are \smccl{}
all-reduces.}
\label{tab:rederr}
\end{table}

\paragraph{Step time.} Table~\ref{tab:step} breaks down the training step
on GB10. A step consists of the forward pass, the backward pass, the DP
gradient all-reduce and the AdamW update. For each data type, the first row
is the reference: one copy of the model, trained on the whole batch without
parallelism and without collectives. The TP$\times$DP rows run the 16-rank
model in cooperative mode (coop) and with a process per rank under MPS (ppr).
The column \emph{coll.} is the GPU time of the collectives in a step. The
column \emph{exposed comm} is the time that the collectives add to the step,
measured as the step time minus the time of the same step with every
collective skipped. It is smaller than coll.\ when the collectives overlap
other work, and larger when they slow down the work around them. All rows use
the same harness (\code{bench/step\_bench.py}). Absolute times are not
representative (\S\ref{sec:fidelity}), because each node's 8 TP ranks repeat
the replicated work on a single GPU. In cooperative mode, the collectives do
not overlap other work, so almost all of their time adds to the step. Moving
to bf16 halves both the step and the collectives.

\begin{table}[t]
\centering\small
\begin{tabular}{@{}llrrr@{}}
\toprule
Variant & dtype & step & exposed comm & coll. \\
\midrule
no parallelism & fp32 & 31.1 & -- & -- \\
TP$\times$DP, coop & fp32 & 120.1 & 15.1 & 15.5 \\
TP$\times$DP, ppr & fp32 & 112.5 & 15.3 & 30.7 \\
no parallelism & bf16 & 17.3 & -- & -- \\
TP$\times$DP, coop & bf16 & 63.3 & 7.3 & 8.0 \\
TP$\times$DP, ppr & bf16 & 63.7 & 16.7 & 14.2 \\
\bottomrule
\end{tabular}
\caption{This table shows the GPT training step time in ms on GB10 with 16
ranks (TP 8 $\times$ DP 2). \emph{No parallelism} is one copy of the model
without collectives. \emph{coll.}\ is the GPU time of the collectives, and
\emph{exposed comm} is the time they add to the step. On B200 with bf16, the
step takes 4.0~ms without parallelism and 10.1~ms for the cooperative
TP$\times$DP model. In the cooperative step, the exposed
communication is 4.1~ms, and the collectives take 4.1~ms.}
\label{tab:step}
\end{table}

\subsection{Pipeline parallelism}
\label{sec:eval-pp}
This work built a pipeline-parallel version of the GPT on \smccl{}'s
point-to-point support (\S\ref{sec:eval-p2p}). It uses Megatron's two
schedules~\cite{megatron-sc21}. In \emph{1F1B}, each rank holds one
contiguous slice of the layers. In \emph{interleaved 1F1B}, the layers are
cut into twice as many slices, and each rank holds two of them. Megatron
calls each slice a \emph{model chunk}. Figure~\ref{fig:stacks}(b) shows the call
stack of one exchange between two pipeline ranks.

On GB10, the pipeline matches the single-GPU model. With one microbatch, the
loss and every gradient are exactly equal. With several microbatches, they
differ by at most $4.7\times10^{-7}$, which is the rounding error from
splitting the batch. Real NCCL on 2, 4 and 8 B200s and \smccl{} with the same
number of ranks on a single B200 give fp32 bit-identical loss and gradients
in all three of \smccl{}'s launch modes. The check compares the exact loss
of the first step and a SHA-256 hash of the bytes of each rank's gradients.
These runs use PyTorch's
deterministic algorithms. Without them, the rounding in attention's backward
pass changes from run to run, even on a single GPU.

This work also checked the result without a framework, using a forward
pass of the GPT's layers written in C++ with cuBLAS and kernels that use no
atomics. Each rank
receives a microbatch from the previous rank with \code{ncclRecv}, runs its
layers, and sends the result on with \code{ncclSend}. On 2, 4 and 8 B200s,
the output on real NCCL and on \smccl{} is fp32 bit-identical to that of
one rank running every layer. A future companion paper~\cite{smccl-usecases}
will compare step times.

\subsection{Other uses}
\label{sec:usecases-other}

\paragraph{Continuous integration for distributed training code.} A
16-rank TP$\times$DP training step runs on a desktop GPU and issues the same
collectives as on a cluster. Tests can therefore cover node shapes, splits,
algorithms and protocols that a fixed cluster does not offer.

\paragraph{Debugging.} Errors in the order of collectives across
communicators, deadlocks and incorrect split colors can be reproduced on a
single GPU, with one debugger and one profiler for all ranks. When a
collective times out, \smccl{} aborts its kernels and reports an error, so a
hang becomes a diagnosable failure.

\paragraph{Numerics.} Because reductions follow NCCL's order, the
low-precision error of each algorithm can be measured directly
(Table~\ref{tab:rederr}). When two runs diverge, a bisection over the
collectives can identify the first one whose results differ.

\paragraph{Teaching and research on NCCL.} In cooperative mode, all ranks
run in one kernel on one GPU. NCCL's device code can therefore be
instrumented and stepped through in a single debugger session, which is
much harder across several GPUs and nodes. The stacks in
Figure~\ref{fig:stacks} were captured in this way.

\paragraph{Prototyping.} New parallel schemes, such as sequence parallelism,
Async TP~\cite{wang-overlap} or kernels that use NCCL's device API, can be
developed and verified for correctness before any cluster time is spent on
them. A future
companion paper~\cite{smccl-usecases} will show how this approach was used to
build, debug and measure sequence parallelism, Async TP, CUDA-graph capture of the training
step, Async TP fused into a GEMM through the device API, and MoE expert
parallelism with its communication fused into the experts' GEMM.

\section{Limitations and future work}
\label{sec:limits}

\paragraph{Scale.} The product $\mathit{nRanks}\times\mathit{nChannels}$ is
bounded by the SM count, which is 48 on GB10 and 148 on B200, and all ranks
share a single GPU's memory (\S\ref{sec:eval-calib}).

\paragraph{Coverage.} \smccl{} has no proxy, network transport, NVLS, CollNet
or user-buffer registration. Green contexts in one process need \smccl{}'s launcher, which delays
some of the application's CUDA calls to avoid a deadlock (\S\ref{sec:impl}). Of NCCL's device API,
\smccl{} implements only the LSA part: symmetric windows, LSA pointers and
LSA barriers (\S\ref{sec:design-devapi}). It does not implement multimem,
which uses the reduction hardware of NVLink switches (NVLS), or GPU-Initiated
Networking (GIN, \S\ref{sec:background}). Rings follow rank order rather than
the result of a topology search. Every communicator created by a split must
have the same number of ranks on each of its nodes
(\S\ref{sec:design-split}). The caller, not NCCL's tuner, chooses the
algorithm and protocol.

\paragraph{Per-call overhead.} On B200, an 8-byte all-reduce takes a median
of 14.4~$\mu$s per call in cooperative mode and 28.8~$\mu$s with green
contexts, against 13.2~$\mu$s on NCCL (Table~\ref{tab:lat}). Most of the
additional time is spent in the host rendezvous (\S\ref{sec:eval-lat}). A
process per rank avoids this cost, with a median of 7.8~$\mu$s.

\paragraph{Group calls.} In green-context and process-per-rank modes,
\smccl{} launches one kernel per collective, where NCCL batches a group's
collectives on one communicator into a single kernel. Supporting this needs
NCCL-style host packing and the full device function table. Both are
planned for the near future.

\paragraph{Future work.} The next steps for this work are to support CUDA
graphs in the cooperative and green-context modes, and to add multimem and
GIN to the device API, together with a latency model for peer accesses. Further steps are to
model inter-node links, with CTAs acting as the NIC, and to load the ring
orders of real systems (\S\ref{sec:fidelity}).

\section{Related work}
\label{sec:related}

\paragraph{Simulators of distributed training.} ASTRA-sim~\cite{astrasim,astrasim2}
and SimAI~\cite{simai} model the time of collectives and computation on large
systems, and SimAI reuses NCCL's algorithms to generate network traffic.
Neither computes any data, so neither can expose numerical or functional
bugs. \smccl{} complements them: it computes real data in NCCL's order, and
only its timing is approximate.

\paragraph{Substitute process groups.} PyTorch's distributed
package~\cite{pytorch-ddp} offers Gloo, which runs collectives on the CPU
with different reduction kernels and a different reduction order. PyTorch's
fake process group lets one process act as any rank for tracing and
compilation, but by design it ``would produce wrong results for every
collective''~\cite{torch-src}. \code{LocalTensor}, which is intended for
debugging, holds the shards of all ranks in one process and implements
collectives as local reductions over the shards~\cite{torch-src}. It is the
closest in concept to \smccl{}'s cooperative mode. However, it sums the
shards one after another in rank order rather than in NCCL's ring or tree
order, so its bf16 results can differ from those of a cluster. \smccl{} runs
NCCL's kernels and therefore follows NCCL's order.

\paragraph{NCCL with several ranks per GPU.} NCCL's experimental
\code{NCCL\_MULTI\_RANK\_GPU\_ENABLE} option~\cite{nccl-env} runs the
unmodified library with several ranks sharing a GPU (\S\ref{sec:background}).
\smccl{} differs from it in four ways. First, in cooperative mode, a single
launch guarantees that the CTAs of all ranks are resident at the same time,
whereas NCCL can hang if they are not. Second, \smccl{} targets tens of ranks
per GPU (16 in this paper's case study, and up to 48 on GB10) rather than
about two. Third, the user declares nodes and localRanks, so that trees and
PAT take the shape of a multi-node system rather than that of a single node.
Fourth, \smccl{} can run ranks as threads of one process as well as separate
processes. A direct comparison of the two on a single GPU is left to future
work.

\paragraph{Collective algorithm frameworks.} MSCCL/MSCCLang~\cite{msccllang}
and TACCL~\cite{taccl} synthesize or express new collective algorithms and
run them in an NCCL-derived runtime on real GPUs. \smccl{} could host such
algorithms on a single GPU for functional testing.

\paragraph{Analyses of NCCL.} Hu et al.~\cite{demystifying-nccl} analyze
NCCL's protocols and algorithms. \smccl{}'s bandwidth model
(\S\ref{sec:eval-bw}) derives the memory traffic of each collective per byte
of busbw directly from NCCL's primitives.

\paragraph{Parallelism schemes.} The tensor and pipeline parallelism of
Megatron-LM~\cite{megatron,megatron-sc21} are the workloads of this paper's
case study. A future companion paper~\cite{smccl-usecases} will add sequence
parallelism~\cite{korthikanti}, overlap by decomposition~\cite{wang-overlap}
and MoE expert parallelism.

\paragraph{MoE communication libraries.} DeepEP~\cite{deepep} introduced
expert-parallel dispatch and combine kernels that write tokens directly into
the memory of peer GPUs. Its second version is built on NCCL's device API
instead of NVSHMEM. NCCL EP~\cite{ncclep} brings the same operations into
NCCL and uses only the device API. It runs on \smccl{} unmodified within a
node (\S\ref{sec:design-devapi}).

\section{Conclusion}
\label{sec:conclusion}

This work presented \smccl{}, which runs NCCL's unmodified device code as
many ranks on a single GPU. A rank is a set of SMs, and a connector is a
buffer in global memory. The ranks run in one cooperative kernel, with green
contexts, or as one process per rank under MPS. Communicator splits and fused
group calls make the standard layout, with TP inside a node and DP across
nodes, efficient to run. An NCCL API layer runs application code and
nccl-tests without changes.

On B200, an 8-byte all-reduce with a process per rank takes 7.8~$\mu$s,
against 13.2~$\mu$s for NCCL on two GPUs. For large messages, the throughput
is comparable to that of NCCL until the bandwidth of the GPU's memory becomes
the limit. A 16-rank GPT training step matches the same model without
parallelism within fp32 rounding, and in bf16 it stays within the rounding
error of bf16 runs without parallelism. A pipeline-parallel GPT built on
NCCL's unmodified point-to-point kernel is fp32 bit-identical to real NCCL on
2, 4 and 8 B200s. \smccl{} also supports NCCL's device API, and NVIDIA's NCCL
EP runs on it unchanged. A future companion paper~\cite{smccl-usecases} will
show how \smccl{} is used to build and compare parallelism designs on a
single GPU. \smccl{} is available at \url{https://github.com/whatdhack/smccl}.

\bibliographystyle{plain}
\bibliography{refs}

\begin{thebibliography}{10}

\bibitem{msccllang}
Meghan Cowan, Saeed Maleki, Madanlal Musuvathi, Olli Saarikivi, and Yifan
  Xiong.
\newblock {MSCCLang}: Microsoft collective communication language.
\newblock In {\em Proceedings of the 28th ACM International Conference on
  Architectural Support for Programming Languages and Operating Systems, Volume
  2 (ASPLOS '23)}, pages 502--514. ACM, 2023.

\bibitem{ncclep}
Amos Goldman, Nimrod Boker, Maayan Sheraizin, et~al.
\newblock {NCCL EP}: Towards a unified expert parallel communication {API} for
  {NCCL}.
\newblock arXiv:2603.13606 [cs.DC], 2026.
\newblock v3, April 2026. Code:
  \url{https://github.com/NVIDIA/nccl-extensions}.

\bibitem{smccl-usecases}
Subrata Goswami.
\newblock What one {GPU} tells you about multi-{GPU} parallelism: Use cases of
  {SMCCL}, 2027.
\newblock Companion paper, in preparation.

\bibitem{demystifying-nccl}
Zhiyi Hu, Siyuan Shen, Tommaso Bonato, Sylvain Jeaugey, Cedell Alexander, Eric
  Spada, James Dinan, Jeff Hammond, and Torsten Hoefler.
\newblock Demystifying {NCCL}: An in-depth analysis of {GPU} communication
  protocols and algorithms.
\newblock arXiv:2507.04786 [cs.DC], 2025.
\newblock v3, March 2026.

\bibitem{nanogpt}
Andrej Karpathy.
\newblock nano{GPT}.
\newblock \url{https://github.com/karpathy/nanoGPT}.

\bibitem{korthikanti}
Vijay~Anand Korthikanti, Jared Casper, Sangkug Lym, Lawrence McAfee, Michael
  Andersch, Mohammad Shoeybi, and Bryan Catanzaro.
\newblock Reducing activation recomputation in large transformer models.
\newblock In {\em Proceedings of Machine Learning and Systems 5 (MLSys 2023)},
  2023.
\newblock arXiv:2205.05198.

\bibitem{pytorch-ddp}
Shen Li, Yanli Zhao, Rohan Varma, Omkar Salpekar, Pieter Noordhuis, Teng Li,
  Adam Paszke, Jeff Smith, Brian Vaughan, Pritam Damania, and Soumith Chintala.
\newblock {PyTorch} distributed: Experiences on accelerating data parallel
  training.
\newblock {\em Proceedings of the VLDB Endowment}, 13(12):3005--3018, 2020.

\bibitem{megatron-sc21}
Deepak Narayanan, Mohammad Shoeybi, Jared Casper, Patrick LeGresley, Mostofa
  Patwary, Vijay Korthikanti, Dmitri Vainbrand, Prethvi Kashinkunti, Julie
  Bernauer, Bryan Catanzaro, Amar Phanishayee, and Matei Zaharia.
\newblock Efficient large-scale language model training on {GPU} clusters using
  {Megatron-LM}.
\newblock In {\em Proceedings of the International Conference for High
  Performance Computing, Networking, Storage and Analysis (SC '21)}, pages
  1--15. ACM, 2021.

\bibitem{nccl}
{NVIDIA}.
\newblock {NCCL}: Optimized primitives for collective multi-{GPU}
  communication.
\newblock \url{https://github.com/NVIDIA/nccl}.
\newblock Version 2.32.3.

\bibitem{nccl-env}
{NVIDIA}.
\newblock {NCCL} user guide: Environment variables
  ({NCCL\_MULTI\_RANK\_GPU\_ENABLE}).
\newblock
  \url{https://docs.nvidia.com/deeplearning/nccl/user-guide/docs/env.html}.
\newblock NCCL 2.32.3 documentation; the variable exists since NCCL 2.30,
  experimental.

\bibitem{torch-src}
{PyTorch Contributors}.
\newblock {PyTorch} 2.13: fake process group and {LocalTensor}.
\newblock \url{https://github.com/pytorch/pytorch}, 2026.
\newblock Release v2.13.0; \texttt{torch/distributed/\_backends/fake.py} and
  \texttt{torch/distributed/\_local\_tensor}.

\bibitem{astrasim}
Saeed Rashidi, Srinivas Sridharan, Sudarshan Srinivasan, and Tushar Krishna.
\newblock {ASTRA-SIM}: Enabling {SW/HW} co-design exploration for distributed
  {DL} training platforms.
\newblock In {\em 2020 IEEE International Symposium on Performance Analysis of
  Systems and Software (ISPASS)}, pages 81--92. IEEE, 2020.

\bibitem{taccl}
Aashaka Shah, Vijay Chidambaram, Meghan Cowan, Saeed Maleki, Madan Musuvathi,
  Todd Mytkowicz, Jacob Nelson, Olli Saarikivi, and Rachee Singh.
\newblock {TACCL}: Guiding collective algorithm synthesis using communication
  sketches.
\newblock In {\em 20th USENIX Symposium on Networked Systems Design and
  Implementation (NSDI 23)}, pages 593--612, Boston, MA, April 2023. USENIX
  Association.

\bibitem{megatron}
Mohammad Shoeybi, Mostofa Patwary, Raul Puri, Patrick LeGresley, Jared Casper,
  and Bryan Catanzaro.
\newblock Megatron-{LM}: Training multi-billion parameter language models using
  model parallelism.
\newblock arXiv:1909.08053 [cs.CL], 2019.

\bibitem{wang-overlap}
Shibo Wang, Jinliang Wei, Amit Sabne, Andy Davis, Berkin Ilbeyi, Blake
  Hechtman, Dehao Chen, Karthik~Srinivasa Murthy, Marcello Maggioni, Qiao
  Zhang, Sameer Kumar, Tongfei Guo, Yuanzhong Xu, and Zongwei Zhou.
\newblock Overlap communication with dependent computation via decomposition in
  large deep learning models.
\newblock In {\em Proceedings of the 28th ACM International Conference on
  Architectural Support for Programming Languages and Operating Systems, Volume
  1 (ASPLOS '23)}, pages 93--106. ACM, 2023.

\bibitem{simai}
Xizheng Wang, Qingxu Li, Yichi Xu, Gang Lu, Dan Li, Li~Chen, Heyang Zhou,
  Linkang Zheng, Sen Zhang, Yikai Zhu, Yang Liu, Pengcheng Zhang, Kun Qian,
  Kunling He, Jiaqi Gao, Ennan Zhai, Dennis Cai, and Binzhang Fu.
\newblock {SimAI}: Unifying architecture design and performance tuning for
  large-scale large language model training with scalability and precision.
\newblock In {\em 22nd USENIX Symposium on Networked Systems Design and
  Implementation (NSDI 25)}, pages 541--558, Philadelphia, PA, April 2025.
  USENIX Association.

\bibitem{astrasim2}
William Won, Taekyung Heo, Saeed Rashidi, Srinivas Sridharan, Sudarshan
  Srinivasan, and Tushar Krishna.
\newblock {ASTRA-sim2.0}: Modeling hierarchical networks and disaggregated
  systems for large-model training at scale.
\newblock In {\em 2023 IEEE International Symposium on Performance Analysis of
  Systems and Software (ISPASS)}. IEEE, 2023.

\bibitem{deepep}
Chenggang Zhao, Shangyan Zhou, Liyue Zhang, Chengqi Deng, Zhean Xu, Yuxuan Liu,
  Kuai Yu, Jiashi Li, and Liang Zhao.
\newblock {DeepEP}: an efficient expert-parallel communication library.
\newblock \url{https://github.com/deepseek-ai/DeepEP}, 2025.
\newblock V2.6.

\end{thebibliography}

\appendix
\section{Reproduction}
\label{app:repro}

\begin{lstlisting}
make -j20                                   # build/libsmccl.so
python tests/test_collectives.py            # 1142 cases
python tests/test_dtypes.py                 # data types x operators
python tests/test_split.py                  # split, group calls
python tests/test_sendrecv.py               # point-to-point
python tests/test_gpt_pp.py                 # pipeline-parallel GPT
modal run modal/nccl_perf_modal.py::pp --full 1 --tps 2,4,8 --micros 8,16
make nccl-tests
python scripts/nccl_tests.py --ranks 8 all_reduce_perf -b 8 -e 128M -f 4 -c 1
python bench/step_bench.py --dtype bf16     # GPT step, every TP variant
python bench/reduction_error.py
modal run modal/nccl_perf_modal.py::main           # latency sweep (B200)
modal run modal/nccl_perf_modal.py::membw          # calibration (B200)
modal run modal/nccl_perf_modal.py::same_machine   # bandwidth table (B200)
modal run modal/nccl_perf_modal.py::profile --max-bytes 8 --same   # latency table
python paper/figures/make_figures.py modal/results # Figs. 4-5
\end{lstlisting}

Table~\ref{tab:raw} lists where each result's raw data lives in the
repository.

\begin{table}[h]
\centering\footnotesize
\begin{tabular}{@{}ll@{}}
\toprule
Result & Raw data \\
\midrule
Table~\ref{tab:lat} & \code{NCCL\_vs\_smccl\_on\_B200.md}, \S2.6 \\
Fig.~\ref{fig:latency} & \code{nccl\_perf\_B200\_20261117\_024055.txt} \\
Tables~\ref{tab:sm}, \ref{tab:hbm}; Fig.~\ref{fig:calib} & \code{membw\_B200\_20261126\_153627.txt} \\
 & \code{membw\_GB10\_20261126\_153540.txt} \\
Table~\ref{tab:nvlink} & \code{membw\_B200\_20261122\_153030.txt} \\
Table~\ref{tab:ls} & \code{same\_machine\_B200\_20261121\_135207.txt} \\
 & \code{membw\_B200\_20261122\_153030.txt} \\
Table~\ref{tab:bw} & \code{same\_machine\_B200\_20261121\_135207.txt} \\
\S\ref{sec:eval-p2p}, B200 & \code{nccl\_perf\_p2p\_B200\_20261210\_001940.txt} \\
Table~\ref{tab:rederr} & \code{reduction\_error\_bf16\_gb10.json} \\
Table~\ref{tab:step} & \code{step\_gb10.json}, \code{step\_b200.json} \\
\S\ref{sec:eval-pp}, B200 & \code{pp\_digests\_b200.json} \\
nccl-tests & \code{nccl-tests-gb10/}, \code{nccl-tests-b200/} \\
\bottomrule
\end{tabular}
\caption{This table lists the raw data for each result. The \code{.txt} files are in
\code{modal/results/}. The \code{.json} files and the \code{nccl-tests} directories are
in \code{bench/results/}. The Nsight Systems reports behind Table~\ref{tab:lat}
are not included.}
\label{tab:raw}
\end{table}

\section{Derivation of the traffic model}
\label{app:traffic}
This appendix derives the factor $f$ of \S\ref{sec:eval-bw}, the bytes of
memory traffic that one rank causes for each byte of busbw, for the
out-of-place ring collectives.

\paragraph{Setup.} With $n$ ranks, each channel of a ring collective works
on its data in loop iterations, and NCCL splits the data of one iteration
into $n$ \emph{chunks} of $c$ bytes, one for each rank (\code{chunkCount}
in \code{runRing}). In each step, every rank works on one chunk.
Table~\ref{tab:traffic} lists the steps of NCCL's \code{runRing} in
\code{all\_reduce.h}, \code{all\_gather.h} and \code{reduce\_scatter.h}. Each
step is a call to one of NCCL's primitives, and its name says what it does
with the chunk. The measurements register no buffers, so every send goes
into the receive buffer of the next rank's connector. The memory traffic of
a step therefore follows from the parts of the name:
\begin{itemize}
\item \emph{Recv} reads $c$ bytes from the rank's connector buffer.
\item \emph{Reduce} also reads $c$ bytes of the rank's own input and adds
  them to the received data.
\item \emph{Copy} writes $c$ bytes to the output buffer.
\item \emph{Send} writes $c$ bytes into the next rank's connector buffer.
  When a step starts with \emph{Send} or \emph{CopySend}, it first reads
  the $c$ bytes from the input buffer.
\end{itemize}
The prefix \emph{direct} does not change the traffic when no buffers are
registered.

\begin{table*}[t]
\centering\small
\begin{tabular}{@{}llrrrrr@{}}
\toprule
Collective & Primitive (steps) & Times & Read & Written & Memory traffic & Next-rank \\
\midrule
All-reduce & \code{directSend} & 1 & input & next & $2c$ & $c$ \\
 & \code{directRecvReduceDirectSend} & $n-2$ & buffer, input & next & $3c$ & $c$ \\
 & \code{directRecvReduceCopyDirectSend} & 1 & buffer, input & output, next & $4c$ & $c$ \\
 & \code{directRecvCopyDirectSend} & $n-2$ & buffer & output, next & $3c$ & $c$ \\
 & \code{directRecv} & 1 & buffer & output & $2c$ & 0 \\
 & \emph{total} & $2n-1$ & & & $(6n-4)c$ & $2(n-1)c$ \\
\midrule
All-gather & \code{directCopySend} & 1 & input & output, next & $3c$ & $c$ \\
 & \code{directRecvCopyDirectSend} & $n-2$ & buffer & output, next & $3c$ & $c$ \\
 & \code{directRecv} & 1 & buffer & output & $2c$ & 0 \\
 & \emph{total} & $n$ & & & $(3n-1)c$ & $(n-1)c$ \\
\midrule
Reduce-scatter & \code{send} & 1 & input & next & $2c$ & $c$ \\
 & \code{recvReduceSend} & $n-2$ & buffer, input & next & $3c$ & $c$ \\
 & \code{recvReduceCopy} & 1 & buffer, input & output & $3c$ & 0 \\
 & \emph{total} & $n$ & & & $(3n-1)c$ & $(n-1)c$ \\
\bottomrule
\end{tabular}
\caption{This table shows the memory traffic of one rank in an out-of-place
ring collective with $n$ ranks, for one chunk of $c$ bytes per step.
``Input'' and ``output'' are the application's send and receive buffers
(\code{sendbuff} and \code{recvbuff} of the NCCL call), which are separate
because the collective is out of place. ``Buffer'' is the rank's connector
buffer, and ``next'' is the connector buffer of the next rank in the ring.
``Memory traffic'' counts the bytes that the rank reads from and writes to
memory in each step, including its write to ``next''. ``Next-rank'' is the part
written to ``next'', the only part that crosses NVLink on a cluster. On a
cluster, this write lands in the next GPU's memory, not in the rank's own.
In the same step, the previous rank writes the same number of bytes into
this rank's connector buffer. Each GPU's memory therefore carries exactly
the memory traffic of one rank: the local reads and writes of its own rank
and the next-rank write of its previous rank.}
\label{tab:traffic}
\end{table*}

\paragraph{P2P read mode.} Table~\ref{tab:traffic} assumes NCCL's P2P
transport in write mode, in which each connector's buffer sits in the
receiver's memory and the sender writes into it over NVLink. NCCL also has a
read mode, in which the buffer of the Simple protocol sits in the sender's
memory and the receiver reads it over NVLink. In read mode, the remote
access of a step is a read rather than a write, but every step still moves
the same number of bytes, and each GPU's memory still carries the memory
traffic of one rank. The factor $f$ is therefore the same in both modes. The
B200 runs used write mode: NCCL's log reports every channel as
\code{P2P/CUMEM}, without the \code{/read} suffix that it adds in read mode.
On \smccl{}, every buffer is in the same GPU's memory, so the mode does not
apply.

\paragraph{The last step.} In each step, every rank handles a different chunk,
and each chunk travels once around the ring. Take 4 ranks in the ring
$0 \to 1 \to 2 \to 3 \to 0$. In a reduce-scatter, rank~0 owns the sum of
chunk~0. Rank~1 sends its part $x_1$ (\code{send}). Rank~2 adds its part
and sends $x_1+x_2$, and rank~3 adds its part and sends $x_1+x_2+x_3$
(\code{recvReduceSend}). In the last step, rank~0 adds its own part and
writes the complete sum $x_0+x_1+x_2+x_3$ to its output
(\code{recvReduceCopy}). Rank~0 owns this chunk, so it sends nothing. In an
all-gather, rank~0's chunk must reach every other rank. Rank~0 copies it to
its own output and sends it (\code{directCopySend}). Ranks~1 and~2 each
store a copy and forward it (\code{directRecvCopyDirectSend}). In the last
step, rank~3 stores a copy and does not forward it (\code{directRecv}),
because the next rank, rank~0, is where the chunk started. In both
collectives, a chunk has visited every rank after $n-1$ hops, and sending it
once more would return it to its start. The last step therefore reads and
writes memory but sends nothing.

\paragraph{Bytes sent.} An all-gather and a reduce-scatter each take $n$
steps, and every step except the last one sends a chunk to the next rank.
Each rank therefore sends $(n-1)c$ bytes. A ring all-reduce is a
reduce-scatter followed by an all-gather. NCCL merges the last step of the
reduce-scatter with the first step of the all-gather into one step
(\code{directRecvReduceCopyDirectSend}), so an all-reduce takes $2n-1$
steps. In a reduce-scatter alone, that step would be the last one and send
nothing. In an all-reduce, it also serves as the first step of the
all-gather and sends a chunk. Each half therefore still sends $(n-1)c$ bytes, so each rank sends
$2(n-1)c$ bytes in total.

\paragraph{Bus bandwidth.} nccl-tests defines the algorithm bandwidth as
$\mathrm{algbw} = S/t$, where $S$ is the size of the collective and $t$ its
time. For one loop iteration, $S = nc$. The bus bandwidth is
$\mathrm{busbw} = \mathrm{algbw} \cdot 2(n-1)/n$ for all-reduce and
$\mathrm{algbw} \cdot (n-1)/n$ for all-gather and reduce-scatter. In all
three cases, $\mathrm{busbw} \cdot t$ is exactly the number of bytes that
each rank sends: $2(n-1)c$ for all-reduce and $(n-1)c$ for the other two.
The busbw is therefore the rate at which each rank sends data.

\paragraph{The factor $f$.} The factor $f$ is the memory traffic of one rank
divided by the bytes that the rank sends:
\[
f = \frac{\text{bytes that one rank reads and writes in memory}}{\text{bytes that the rank sends}}.
\]
Since busbw is the rate at which a rank sends, $f$ is also the memory traffic
per byte of busbw. The numerator is the sum of the Memory traffic column of
Table~\ref{tab:traffic} over all steps. For an all-gather, the first step
moves $3c$, each of the $n-2$ middle steps $3c$, and the last step $2c$:
\[
3c + 3c\,(n-2) + 2c = (3n-1)c.
\]
For a reduce-scatter, the first step moves $2c$, each middle step $3c$, and
the last step $3c$, which gives the same total:
\[
2c + 3c\,(n-2) + 3c = (3n-1)c.
\]
The all-gather copies its input to its own output in its first step, while
the reduce-scatter reads its input once more in its last step, so the two
totals agree. For an all-reduce, the sum is
\[
2c + 3c\,(n-2) + 4c + 3c\,(n-2) + 2c = (6n-4)c.
\]
This is the traffic of a reduce-scatter and an all-gather, $2(3n-1)c$, less
the $2c$ saved by the merged step, which moves $4c$ instead of $3c + 3c$.
Dividing by the bytes sent gives
\begin{align*}
f_{\mathrm{all\text{-}reduce}} &= \frac{(6n-4)c}{2(n-1)c} = \frac{3n-2}{n-1},\\
f_{\mathrm{all\text{-}gather}} = f_{\mathrm{reduce\text{-}scatter}} &= \frac{(3n-1)c}{(n-1)c} = \frac{3n-1}{n-1}.
\end{align*}
A rank thus causes $f \cdot \mathrm{busbw}$ bytes of memory traffic per
second. Both factors approach 3 as $n$ grows. With 4 ranks, $f = 10/3$ for
all-reduce and $11/3$ for the other two.

\paragraph{A single GPU for all ranks.} On a cluster, each GPU's memory carries
the traffic of one rank, as the caption of Table~\ref{tab:traffic} explains. On \smccl{}, all $n$ ranks share a single GPU,
which therefore carries $n f \cdot \mathrm{busbw}$ bytes per second. For an
all-reduce with 4 ranks, $n f = 13.3$, so the 445.8~GB/s of busbw in
Table~\ref{tab:bw} means about 5.9~TB/s of memory traffic on the single GPU,
close to the HBM ceiling of \S\ref{sec:eval-calib}.

\section{Call stacks of the use cases}
\label{app:stacks}
This appendix shows the call stacks that connect the Python code of the use
cases in \S\ref{sec:usecases} to NCCL's device code. Figure~\ref{fig:stacks}
shows two of them in cooperative mode: a TP all-reduce in the forward pass
of the GPT of \S\ref{sec:eval-gpt}, and a point-to-point exchange of the
pipeline of \S\ref{sec:eval-pp}. Each stack joins three captures of the same
operation: the Python stack, the host C++ stack at the kernel launch, and the
device stack of one GPU thread. They cannot be a single backtrace, because
kernel launches are asynchronous, and the device stack starts at the kernel's
entry point. Frames of PyTorch, the Python runtime and \code{ctypes} are left
out.

\begin{figure*}[t]
\begin{minipage}[t]{0.485\textwidth}
\centering\small (a) TP all-reduce, forward pass
\begin{lstlisting}[basicstyle=\ttfamily\scriptsize,columns=fixed,breaklines=false,frame=single]
Python
  _TPBlock.forward               smccl/gpt.py:128
  _TPBlock.mlp                   smccl/gpt.py:117
  RowParallelLinear.forward      smccl/tp.py:416
  reduce_from_tp                 smccl/tp.py:122
  _ReduceFromTP.forward          smccl/tp.py:110
  TPGroup.all_reduce             smccl/tp.py:50
  all_reduce                     smccl/__init__.py:300
  _group_call                    smccl/__init__.py:291
  group (on exit)                smccl/__init__.py:278
Host C++
  smcclGroupEnd                  csrc/comm.cu:1518
  launchAll                      csrc/comm.cu:1135
  launch: cudaLaunchKernelExC    csrc/comm.cu:1087
Device
  smccl_AllReduce_Ring_Simple_Sum_f32
  ncclKernelMain                 common.h:484
  RunWorkBatch::run              common.h:333
  RunWorkColl::run               all_reduce.h:232
  runRing: directSend            all_reduce.h:47
\end{lstlisting}
\end{minipage}\hfill
\begin{minipage}[t]{0.485\textwidth}
\centering\small (b) Pipeline send and receive
\begin{lstlisting}[basicstyle=\ttfamily\scriptsize,columns=fixed,breaklines=false,frame=single]
Python
  PPGPT.forward_backward         smccl/pp.py:302
  Comm.send_recv                 smccl/__init__.py:231
Host C++
  smcclSendRecv                  csrc/comm.cu:1443
  launchAll                      csrc/comm.cu:1135
  launch: cudaLaunchKernelExC    csrc/comm.cu:1087
Device
  smccl_SendRecv_Ring_Simple_Copy_i8
  ncclKernelMain                 common.h:484

  then, in the threads that send:
  RunWorkBatch::run              sendrecv.h:166
  runSend: directSend            sendrecv.h:29

  and in the threads that receive:
  RunWorkBatch::run              sendrecv.h:172
  runRecv: directRecv            sendrecv.h:47
\end{lstlisting}
\end{minipage}
\caption{This figure shows the call stacks from the application's Python code
to NCCL's device code in cooperative mode, with the outermost call first. (a)
is the all-reduce in the MLP of the GPT's first block, with 16 ranks (TP 8
$\times$ DP 2). (b) is an exchange between two pipeline ranks, taken on
rank~1, which receives an activation from rank~0 and sends a gradient back to
it in the same kernel. The files \code{common.h}, \code{all\_reduce.h} and
\code{sendrecv.h} are NCCL's, unmodified.}
\label{fig:stacks}
\end{figure*}

\paragraph{All-reduce.} The group call of Figure~\ref{fig:stacks}(a) covers
both TP communicators. At the launch, it holds 2 collectives with 16 ranks in
total, and \smccl{} starts one kernel for them (\S\ref{sec:design-fused}).
The other all-reduces of a training step take almost the same path. In the
backward pass, PyTorch's autograd engine calls \code{\_CopyToTP.backward}
from a separate thread, and this function calls \code{TPGroup.all\_reduce}. The DP
all-reduce starts in \code{DPGroup.all\_reduce\_grads} after the backward
pass and joins the path at \code{smccl.all\_reduce}. Its group call holds 8
collectives with 2 ranks each.

\paragraph{Point-to-point.} \code{PPGPT.forward\_backward} passes all
transfers of one round of the schedule to a single \code{smcclSendRecv} call,
which starts one kernel for all ranks. Activations and gradients share this
call. NCCL's \code{sendrecv.h} divides the threads of a rank between sending
and receiving, so rank~1 runs both branches of Figure~\ref{fig:stacks}(b) at
the same time.

\begin{table*}[t]
\centering\small
\begin{tabular}{@{}llll@{}}
\toprule
 & Cooperative & Green contexts & Process per rank \\
\midrule
Python & \code{TPGroup.all\_reduce} & \code{TPGroup.all\_reduce} & \code{NcclTP.all\_reduce} \\
 & \code{group} (on exit) & \code{Comm.enqueue} & \code{nccl.Comm.all\_reduce} \\
\midrule
C entry point & \code{smcclGroupEnd} & \code{smcclEnqueueGreen} & \code{ncclAllReduce} \\
\midrule
Host C++ & \code{launchAll} & \code{smcclEnqueueRank} & \code{collective}, \code{runOps}, \code{runRank} \\
 & \code{launch} & \code{launchRank} & \code{smcclEnqueueRank}, \code{launchRank} \\
\midrule
Kernel launches & 1 for all 16 ranks & 16, one per rank & 16, one per rank \\
Grid (1 channel) & $1\times16$ & $1\times1$ & $1\times1$ \\
\midrule
Device & \multicolumn{3}{c}{\code{ncclKernelMain}, \code{RunWorkBatch::run}, \code{RunWorkColl::run}, \code{runRing}} \\
\bottomrule
\end{tabular}
\caption{This table shows how the stack of Figure~\ref{fig:stacks}(a) differs
between the three launch modes. The Python frames above
\code{\_ReduceFromTP.forward} are the same in all three. The device frames
were captured in cooperative mode and with a process per rank. With green
contexts, they follow from the source code, because every mode launches the
same kernel.}
\label{tab:stacks}
\end{table*}

\paragraph{The three launch modes.} Table~\ref{tab:stacks} compares the
all-reduce in the three modes. Only the frames between the model code and the
kernel change. With green contexts and with a process per rank, each rank
launches its own kernel. With a process per rank, the program enters through
\code{ncclAllReduce}, as an ordinary NCCL program does, and still reaches the
same device code. The pipeline differs in the same way:
\code{smcclSendRecvGreen} launches one kernel for each rank that sends or
receives, and with a process per rank, each rank calls \code{ncclSend} and
\code{ncclRecv}, and the launch happens in \code{ncclGroupEnd}.

\paragraph{How the stacks were captured.} The stacks come from
\code{tests/test\_gpt.py}, \code{tests/test\_gpt\_ppr.py} and
\code{tests/test\_gpt\_pp.py} on GB10. The line numbers refer to release
\code{v1.0} of the repository. The device stacks were taken
with cuda-gdb~13.0, with the all-reduce and send/receive kernels compiled
with \code{-G}. In cooperative mode, one debugger session covers all ranks,
and \code{cuda block} switches between them. The other two modes are harder
to debug. The debugger did not initialize for a rank under MPS, so the
process-per-rank stacks were taken without MPS. With green contexts,
cuda-gdb stopped responding while the contexts were being created, so only the
Python and host stacks could be captured.

\end{document}